\documentclass[reprint,aps,prx,superscriptaddress,longbibliography]{revtex4-2}

\usepackage[english]{babel}
\usepackage{microtype}
\usepackage{amsmath,amssymb,amsthm}
\usepackage{graphicx}
\usepackage{booktabs}
\usepackage{hyperref}
\usepackage{cleveref}
\usepackage{xcolor}
\usepackage{algpseudocode}

\makeatletter
\newcounter{algorithm}
\renewcommand{\thealgorithm}{\arabic{algorithm}}
\def\fps@algorithm{tbp}
\def\ftype@algorithm{8}           
\def\ext@algorithm{loa}
\def\fname@algorithm{Algorithm}
\def\fnum@algorithm{Algorithm~\thealgorithm}

\newcommand{\alg@makecaption}[2]{%
  \hrule height .8pt depth 0pt\relax
  \kern 2pt
  {\raggedright\noindent\textbf{#1}\enspace #2\par}%
  \kern 2pt
  \hrule height .4pt depth 0pt\relax
  \kern 2pt}
\newcommand{\alg@endrule}{\par\kern 2pt\hrule height .4pt depth 0pt\relax}
\newenvironment{algorithm}[1][tbp]
  {\@float{algorithm}[#1]\let\@makecaption\alg@makecaption}
  {\alg@endrule\end@float}
\newenvironment{algorithm*}[1][tbp]
  {\@dblfloat{algorithm}[#1]\let\@makecaption\alg@makecaption}
  {\alg@endrule\end@dblfloat}
\makeatother
\usepackage{multirow}
\usepackage{makecell}
\usepackage{longtable}
\usepackage{float}

\definecolor{ionqgold}{HTML}{FDB515}
\definecolor{ionqorange}{HTML}{F58220}
\definecolor{ionqred}{HTML}{F05323}
\definecolor{ionqredB}{HTML}{E04405}
\definecolor{ionqredC}{HTML}{D93E00}
\hypersetup{
    colorlinks      = false,
    pdfborder       = {0 0 1},
    citebordercolor = {0.961 0.510 0.125},   
    linkbordercolor = {0.961 0.510 0.125},   
    urlbordercolor  = {0.961 0.510 0.125},   
}

\newtheorem{theorem}{Theorem}
\newtheorem{lemma}{Lemma}
\newtheorem{proposition}{Proposition}
\newtheorem{corollary}{Corollary}
\newtheorem{definition}{Definition}
\newtheorem{remark}{Remark}
\crefname{theorem}{Theorem}{Theorems}       \Crefname{theorem}{Theorem}{Theorems}
\crefname{lemma}{Lemma}{Lemmas}             \Crefname{lemma}{Lemma}{Lemmas}
\crefname{proposition}{Proposition}{Propositions} \Crefname{proposition}{Proposition}{Propositions}
\crefname{corollary}{Corollary}{Corollaries} \Crefname{corollary}{Corollary}{Corollaries}
\crefname{definition}{Definition}{Definitions} \Crefname{definition}{Definition}{Definitions}
\crefname{remark}{Remark}{Remarks}          \Crefname{remark}{Remark}{Remarks}

\newcommand{\PPM}{\mathrm{PPM}}

\newcommand{\ket}[1]{\lvert #1 \rangle}

\begin{document}

\title{Logical Compiler for Pauli-based Computation with QLDPC Codes}

\author{Pratyush Anand}
\email{anand43@mit.edu}
\affiliation{Department of Electrical Engineering and Computer Science, Massachusetts Institute of Technology, Cambridge, Massachusetts 02139, USA}
\affiliation{Research Laboratory of Electronics, Massachusetts Institute of Technology, Cambridge, Massachusetts 02139, USA}
\affiliation{IonQ Inc., Boston, Massachusetts 02135, USA}
\author{Dhruv Devulapalli}
\affiliation{IonQ Inc., Boston, Massachusetts 02135, USA}
\author{Brendan Pankovich}
\affiliation{IonQ Inc., Boston, Massachusetts 02135, USA}
\author{Dirk R. Englund}
\affiliation{Department of Electrical Engineering and Computer Science, Massachusetts Institute of Technology, Cambridge, Massachusetts 02139, USA}
\affiliation{Research Laboratory of Electronics, Massachusetts Institute of Technology, Cambridge, Massachusetts 02139, USA}
\author{Johannes Borregaard}
\affiliation{IonQ Inc., Boston, Massachusetts 02135, USA}

\date{\today}

\begin{abstract}
A fault-tolerant quantum compiler translates a high-level quantum algorithm into a logical instruction set architecture (ISA) suited to the underlying error-correcting code and system architecture. For quantum low-density parity-check (QLDPC) codes, Pauli-based computation (PBC) is a natural logical ISA because multi-qubit Pauli product measurements (PPMs) can be executed natively via generalized code surgery. PBC decomposes a circuit into Clifford and non-Clifford operations, with the non-Clifford operations requiring external magic states supplied by dedicated, throughput-limited factories. In this work, we design a logical compiler for QLDPC codes that maximizes the parallel execution of commuting non-Clifford operations in PBC, reducing circuit depth while scheduling execution under magic-state factory supply constraints. Our compiler uses graph-based scheduling to group commuting operations into minimum-depth batches, then exploits the idle time between magic-state deliveries to lower their Pauli weights --- shuffling measurement generators and selectively reintroducing Clifford gates to reduce QLDPC code-surgery space overhead with minimal change in total runtime. Our approach hence co-optimizes both the schedule and representation degrees of freedom of the circuit. Benchmarked across 63 QASMBench circuits and 11 FTCircuitBench Hamiltonian-simulation circuits, our compiler achieves average logical-depth reductions of 30–70\% over a greedy parallelizer and further reduces space overhead by 18.6–25.0\% through canonicalization for a representative factory and code configuration. Finally, to establish rigorous correctness guarantees for the core compiler stages, we formally verify key transformations of our pipeline in Lean 4.

\end{abstract}

\maketitle

\section{Introduction}
\label{sec:intro}

\begin{figure*}[t]
    \centering
    \includegraphics[width=\textwidth]{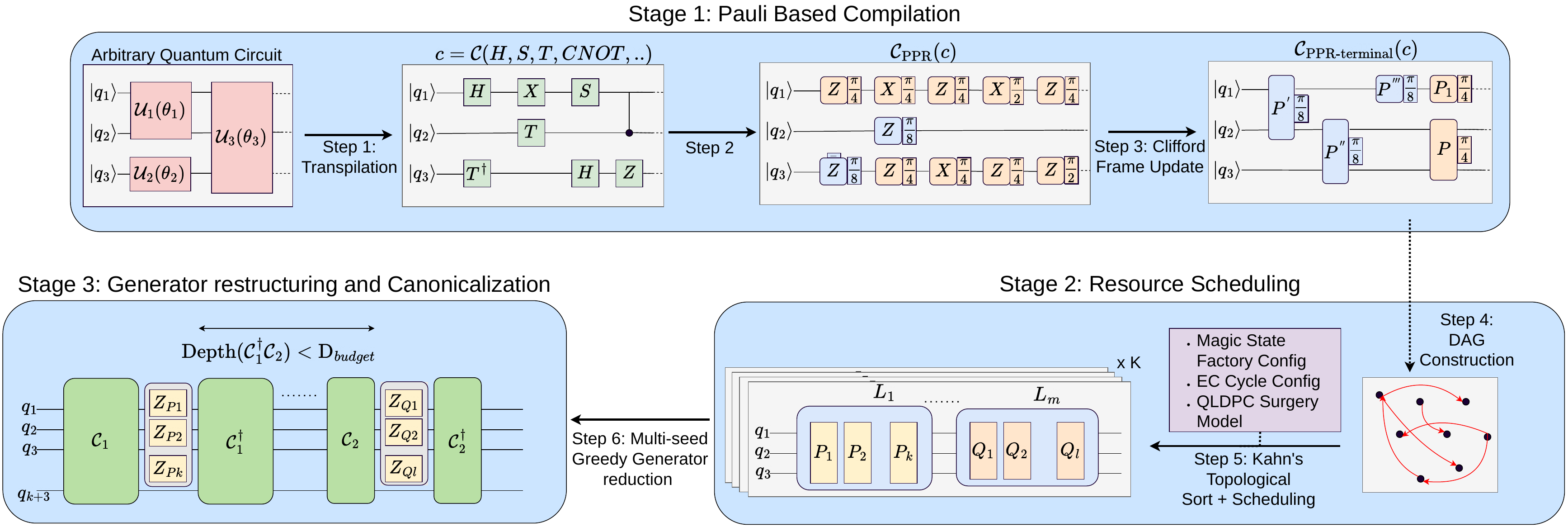}
    \caption{Compiler pipeline: six steps in three stages (\Cref{tab:pipeline}).
    Stage~1 (Steps~1 to~3, \Cref{sec:stage1}) rewrites a Clifford+$T$ circuit as
    T-like rotations followed by a Clifford tail. Stage~2 (Steps~4 and~5,
    \Cref{sec:stage2}) builds the  graph and packs
    minimum-depth schedules. Stage~3 (Step~6,
    \Cref{sec:stage3}) canonicalizes each schedule within a Clifford depth
    budget and keeps the lowest-cost representation and schedule.}
    \label{fig:pipeline}
\end{figure*}

The fault-tolerant execution of a quantum algorithm on physical hardware descends through a deep hierarchy of scales, connecting high-level logical degrees of freedom down to the microscopic physical systems that support them \cite{jones2012layered, PRXQuantum.2.017001}.
Drawing inspiration from classical computer architecture, the quantum computing stack manages this complexity by partitioning the problem into modular layers of abstraction \cite{nielsen2010quantum, jones2012layered, 10.1145/2494568}, ranging from algorithm/unitary synthesis and logical compilation down to quantum error correction (QEC) and physical control \cite{chong2017programming, PRXQuantum.2.017001}.
While isolating and optimizing each layer independently provides a tractable first-order design strategy, rigid boundaries between layers prevent hardware constraints from informing higher-level choices, with reduced performance gains.
Increasingly, co-design across adjacent layers of the stack has proven effective in reducing space-time overheads and relaxing hardware demands, as demonstrated in recent advances such as algorithmic fault tolerance \cite{zhou2025transversal}, unified gate synthesis and magic-state distillation \cite{campbell2017unifying}, QEC-aware compilation \cite{litinski2019game, hofmeyr2025puremagic}, and hardware-tailored decoding \cite{tuckett2018ultrahigh, bausch2024learning}.

Within this stack, the logical compiler layer translates a target unitary operation, with a prescribed approximation tolerance \cite{dawson2005solovay, kliuchnikov2012fast, selinger2012efficient, ross2016optimal}, into an abstract sequence of fault-tolerant logical primitives defined by a logical instruction set architecture (ISA), which are to be realized on physical hardware as prescribed by the underlying QEC code.
Pauli-based computation (PBC) \cite{bravyi2005universal, PhysRevX.6.021043, litinski2019game, Peres2023quantumcircuit, 11249833} has emerged as an attractive paradigm for this logical compilation layer, as it neatly decomposes a quantum circuit into alternating layers of Clifford and non-Clifford operations.
In practice, Clifford operations are often commuted past the non-Cliffords, to be absorbed into final single-qubit measurements \cite{PhysRevX.6.021043,litinski2019game} or classically tracked in software \cite{aaronson2004improved}, reducing the logical program to a sequence of adaptive, multi-qubit Pauli product measurements (PPMs) with substantially lower active depth and gate count \cite{litinski2019game, Peres2023quantumcircuit}.
However, in large, unstructured circuits, this naive commutation typically drives rapid growth in the Pauli weight of the remaining PPMs and demands broad, non-local connectivity across logical qubits.
These burdens are passed directly down to the architecture and have motivated several recent compilation efforts \cite{Peres2023quantumcircuit, hofmeyr2025puremagic, sethi2026optimizing,silva2024multi,kan2025sparo,pflieger2026harvest}.

Existing PBC compilation and scheduling frameworks address these overheads by exploiting structural degrees of freedom in the logical circuit and underlying layout, yet remain largely tailored to two-dimensional surface-code architectures \cite{litinski2019game,silva2024multi,kan2025sparo, pflieger2026harvest, sethi2026optimizing}.
Across static tile-based layouts \cite{litinski2019game, silva2024multi} and dynamic routing or factory-allocation schemes \cite{kan2025sparo,pflieger2026harvest,hofmeyr2025puremagic}, prior work optimizes metrics such as logical cycle depth \cite{silva2024multi,pflieger2026harvest}, space-time volume \cite{litinski2019game,pflieger2026harvest}, or algorithm-level logical error rate \cite{kan2025sparo}.
To manage execution order, these compilers commonly organize sequences of Pauli operations using a directed acyclic graph (DAG) governed by pairwise commutation, unlocking a schedule freedom to reorder and parallelize compatible operations via, e.g., Steiner-tree routing \cite{silva2024multi,kan2025sparo, pflieger2026harvest} and clique reshuffling \cite{sethi2026optimizing}.
Complementarily, algebraic optimization techniques exploit representation freedom by rewriting commuting sets of PPMs into equivalent generating sets or canonical forms \cite{aaronson2004improved} via generator restructuring \cite{sethi2026optimizing}, to reduce operator weights \cite{peres2024reducing} and relieve per-qubit port pressure \cite{sethi2026optimizing}.
However, because these approaches target surface codes on planar architectures, where routing and boundary access are the primary obstacles, they treat magic-state supply as a resource constraint to schedule around rather than an opening for circuit transformation \cite{silva2024multi,kan2025sparo,pflieger2026harvest}.

Moving beyond planar nearest-neighbor layouts toward modular architectures with flexible connectivity --- such as those supported on trapped-ion \cite{kielpinski2002architecture,PhysRevA.89.022317,tripier2026walking,moses2023racetrack}, neutral-atom \cite{xu2024constant,li2024high,poole2025architecture,bluvstein2026fault}, and photonic platforms \cite{dong2023programmable,chan2025practical,bombin2021interleaving,malcolm2026computing} --- relaxes the local routing bottlenecks and unlocks high-rate quantum low-density parity-check (QLDPC) encodings \cite{breuckmann2021quantum,panteleev2022asymptotically,PRXQuantum.4.020321}.
In this non-planar setting, however, the growth in PPM weight and cross-module support induced by commuting Clifford operations to the end of the circuit becomes particularly acute.
While QLDPC codes can dramatically reduce the physical qubit overhead required to store logical information, executing ISA-level logical entangling operations across encoded blocks typically relies on generalized code surgery \cite{cohen2022low, Cowtan2024csscodesurgeryas, ide2025fault, swaroop2026universal, gj8x-n5gg, baspin2025fast}, an extension of lattice surgery \cite{horsman2012surface,landahl2014quantum} to arbitrary QLDPC codes, to realize joint logical PPMs~\footnote{It can be the case that a QLDPC code supports transversal entangling operations \cite{shor1996fault, PhysRevLett.77.3260, eastin2009restrictions}. However, for a general, code-agnostic compiler, code surgery works as a catch-all approach.}.
The space-time cost of these surgery protocols depends heavily on operator weight and the inter-module operations required when a measurement touches multiple modules \cite{cohen2022low, gj8x-n5gg, baspin2025fast}.
At the same time, implementing the non-Clifford PPMs central to PBC requires magic states \cite{bravyi2005universal, zhou2000methodology} supplied by dedicated factories \cite{bravyi2012magic, haah2017magic, litinski2019magic, o2017quantum, itogawa2025efficient, gidney2024magic}, which are resource-intensive and throughput-limited.
Magic state generation is a common bottleneck in runtime execution \cite{litinski2019game, o2017quantum, gidney2024magic}, and when this is the case, the factory cycle sets the tempo for the quantum processor.
Consequently, logical code blocks and surgery routing resources frequently sit idle while waiting for magic states to become available.

In this work, we turn this architectural bottleneck into an optimization opportunity by co-designing PBC compilation with QLDPC-ISA scheduling, as illustrated in Fig.~\ref{fig:pipeline}.
Our framework first follows the established transpilation \cite{litinski2019game,Peres2023quantumcircuit} of a target computation into a sequence of non-Clifford and Clifford PPMs, which sets the magic state demand and fixes the execution cadence of the factories.
By representing pairwise commutation constraints on a DAG and exploring valid topological orderings \cite{kahn1962topological} alongside clique reshuffling \cite{sethi2026optimizing}, the scheduler exploits the circuit's schedule freedom to group commuting non-Clifford PPMs into concurrent execution batches.
To leverage the latent periods dictated by magic state generation, the compiler exploits representation freedom --- applying Clifford conjugations, generator restructuring \cite{sethi2026optimizing}, and stabilizer diagonalization (canonicalization) \cite{aaronson2004improved} --- to transform the PPMs into equivalent representations of lower weight.
Finally, a hardware-aware cost function balances competing execution metrics by accounting for QLDPC code surgery costs, inter-module operations native to the target ISA, and factory-driven delays, to select schedules that minimize overall overhead.
We find that across 63 QASMBench \cite{li2023qasmbench} circuits ($2$--$433$ qubits) and 11 Hamiltonian simulation circuits from FTCircuitBench \cite{harkness2026ftcircuitbench}, our graph-based scheduling achieves average depth reductions of $30$--$70\%$ over a greedy parallelizer, while generator restructuring and canonicalization further reduce space overhead by $18.6$--$25.0\%$ for a representative factory and code configuration. The complete set of benchmark circuits and their corresponding results are provided in Appendix~\ref{app:qasmbench_table}.

\section{Compiler Framework}
\label{sec:pipeline}
\label{sec:background}

Our compiler takes a Clifford+$T$ circuit as input and outputs a schedule of Pauli product measurements (PPMs), grouped into batches that QLDPC code surgery measures together.
We initially assume all-to-all connectivity between logical qubits and that magic states can be supplied to any logical qubit without additional routing overhead.
These assumptions are relaxed later when we extend the compiler to modular architectures. We care about two costs: how long the schedule is (its logical depth), and how much space-overhead the code-surgery needs.
The compiler has six steps in three stages (\Cref{fig:pipeline} and \Cref{tab:pipeline}).

Stage~1 is standard Pauli-based compilation \cite{litinski2019game}, which turns the input circuit into a list of T-like rotations followed by Clifford gates at the end.
Next, Stage~2 schedules the T-like rotations.
Each of these rotations requires a magic state, which are delivered by factories at fixed intervals.
Between factory deliveries, the quantum processor is often idle.
Stage~3 is our main contribution, where we use this idle time to make each batch cheaper to measure, by reducing the Pauli weight of these batches.
The compiler then picks the batch with cheapest surgery cost, among several equally short schedules.

\begin{table}[htbp]
\centering
\caption{Stages and steps of the compiler. Stage~1 is standard Pauli-based
compilation; Stage~2 is Magic-state aware graph-based scheduler, Stage~3 contains the new optimizations.}
\label{tab:pipeline}
\footnotesize
\setlength{\tabcolsep}{4pt}
\begin{tabular}{@{}lcl@{}}
\toprule
Stage & Step & Operation \\
\midrule
1. Pauli-based      & 1 & Transpile to Clifford+$T$ (gridsynth) \\
compilation         & 2 & Expand gates into PPRs \\
                    & 3 & Move Cliffords to the end \\
\midrule
2. Scheduling and   & 4 & Graph based scheduling \\
resource allocation & 5 & Magic-state aware resource allocation \\
\midrule
3. Slack-aware      & 6 & Generator restructuring and \\
optimization        &   &canonicalization\\
\bottomrule
\end{tabular}
\end{table}

\begin{figure*}[t]
    \centering
    \includegraphics[width=0.9\textwidth]{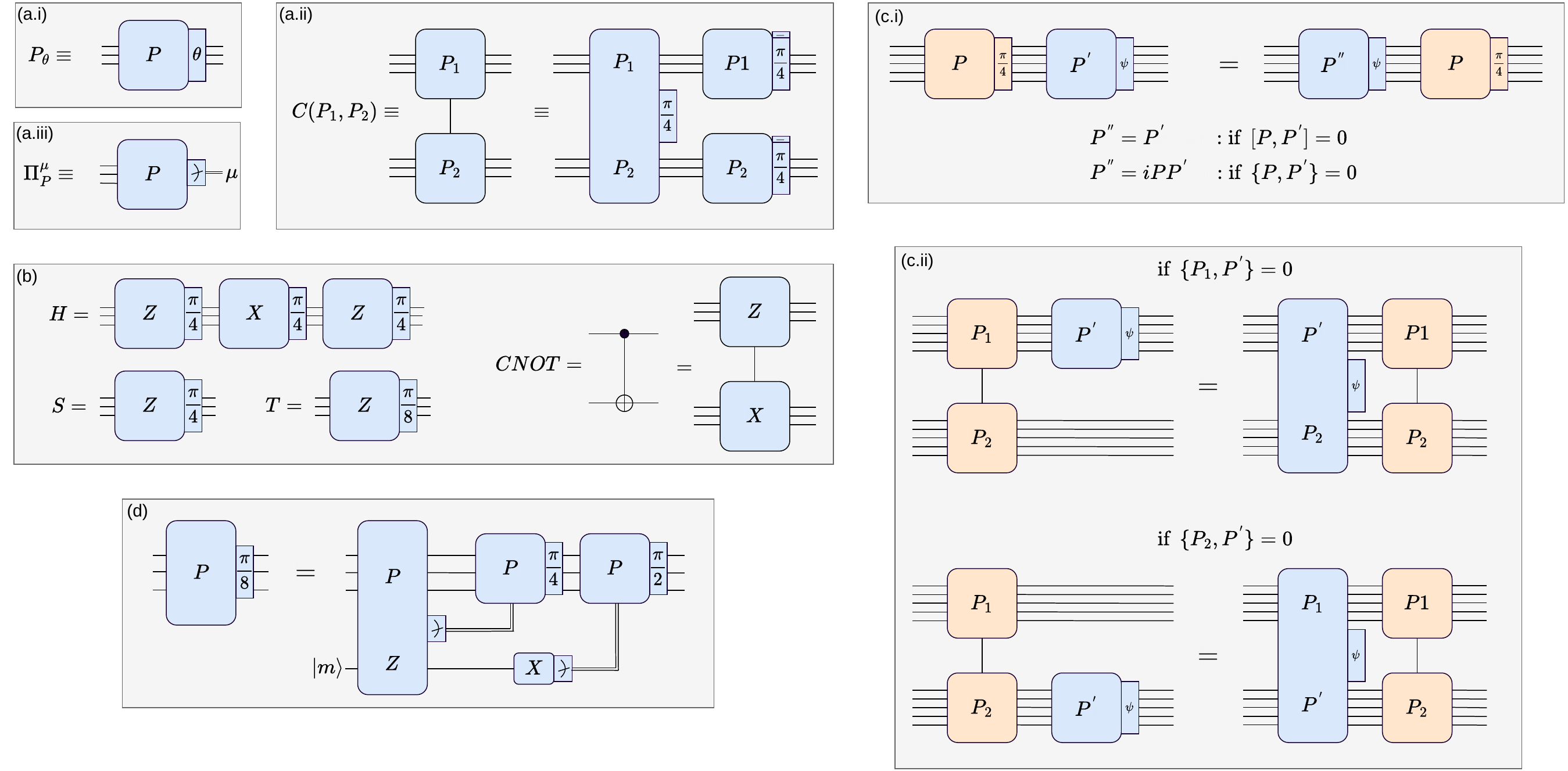}
    \caption{Instruction set architecture for Pauli-based compilation \cite{litinski2019game}
    (a.i) A Pauli product rotation $P_\theta \equiv R_P(\theta)$
    (\Cref{eq:ppr_def}). (a.ii) The two-block Clifford gadget $C(P_1,P_2)$, a quarter-turn on $P_1\otimes P_2$ with inverse
    quarter-turns on each block; $C(Z,X)$ is the CNOT. (a.iii) A Pauli product
    measurement with outcome $\mu$ and projector $\Pi_P^\mu$ (\Cref{sec:ppm}).
    (b) The Clifford+$T$ identities of \Cref{eq:hs_ppr}. (c.i) Moving a Clifford
    quarter-turn $P_{\pi/4}$ past a PPR $P'_\psi$ (\Cref{eq:single_commute}):
    $P'' = P'$ if $[P,P']=0$ and $P'' = iPP'$ if $\{P,P'\}=0$. (c.ii) The same
    rule for $C(P_1,P_2)$ : an anticommuting $P'_\psi$
    picks up the partner block. (d) The T-like PPR injection gadget of
    \Cref{def:gadget}: a joint PPM of $P$ with a fresh ancilla, an ancilla
    measurement, and two classically controlled corrections.}
    \label{fig:ppr_identity}
\end{figure*}

\subsection{Stage 1: Pauli-Based Compilation}
\label{sec:stage1}
\label{sec:transpile}
\label{sec:first_pass}
\label{sec:policy_a}
\label{sec:ppr}
\label{sec:ppm}

In Step~1, we remove the final measurements and use Qiskit~\cite{qiskit} to transpile the circuit into Clifford+$T$ gates only.
This step is based on the Gridsynth (Ross-Selinger synthesis) algorithm~\cite{ross2016optimal}.

Step~2 then consists of writing each gate as a Pauli product rotations (PPRs), which is a rotation whose axis is a multi-qubit Pauli operator
$P \in \{I,X,Y,Z\}^{\otimes n}$:
\begin{equation}
    P_{\theta} \equiv R_P(\theta) = \exp(-i\theta P) = \cos\theta\, I - i \sin\theta\, P.
    \label{eq:ppr_def}
\end{equation}
We use the convention of Litinski~\cite{litinski2019game}, where the Clifford+$T$ gates are products of PPRs \cite{litinski2019game,
Peres2023quantumcircuit, PhysRevX.6.021043, 11249833, qw5z-3bwz}:
\begin{equation}
\begin{split}
    H &= Z_{\pi/4}X_{\pi/4}Z_{\pi/4}, \quad S = Z_{\pi/4}, \quad T = Z_{\pi/8},\\
    CNOT &= (Z\otimes X)_{\pi/4}(I\otimes X)_{-\pi/4}(Z\otimes I)_{-\pi/4}.
\end{split}
\label{eq:hs_ppr}
\end{equation}
We call a PPR \emph{T-like} if $|\theta| = \pi/8$.
These are the expensive operations, as each one consumes a magic state.
PPRs with $|\theta| = \pi/4$ (\emph{Clifford quarter-turns}) or $|\theta| = \pi/2$ (\emph{Pauli rotations}) are Clifford gates.
Step~2 gives $N_T$ T-like PPRs and $N_C$ Clifford PPRs.

Next, all Clifford PPRs are moved to the end of the circuit in Step~3.
A Clifford quarter-turn can be moved past another PPR thereby changing its axis (\Cref{fig:ppr_identity}(c.i)).
With products read in time order, left factor first,
\begin{equation}
    P_{\pi/4}\, P'_\phi = P''_\phi\, P_{\pi/4},
    \qquad
    P'' =
    \begin{cases}
        P' & \text{if } [P,P']=0, \\
        iPP' & \text{if } \{P,P'\}=0.
    \end{cases}
    \label{eq:single_commute}
\end{equation}
If $P$ and $P'$ commute, nothing changes, while if they anticommute, the axis becomes $iPP'$.
When all moves are done, the circuit is a list of T-like PPRs followed by Clifford gates.
This ordering affords a more uniform and flexible scheduling of the T-gates in the presence of magic-state factory supply constraints.
The final Cliffords can be absorbed into the final measurements \cite{litinski2019game}.
We do this in a single pass over the circuit \cite{aaronson2004improved}, in $O(N_C n^2 + N_T n)$ time.
Further details of Steps~1 to~3 can be found in Appendix \ref{app:pipeline}.

We implement each T-like PPR with measurements.
Let $\PPM(P)$ denote the measurement of the (potentially multi-qubit) Pauli operator $P$, which returns the classical output $\mu \in \{+1,-1\}$ and projects the state with the operator $\Pi_P^\mu := \tfrac{1}{2}\,(I+\mu P)$. To apply $R_P(\pi/8)$, a factory supplies a magic state $\ket{m} = (\ket{0} + e^{i\pi/4}\ket{1})/\sqrt{2}$ supported on a fresh ancilla qubit $a$.
We then perform $PPM(P \otimes Z_a)$ followed by $PPM(X_a)$, and then apply Clifford and Pauli feed-forward corrections based on the measurement outcomes \cite{litinski2019game, bravyi2005universal} (see \Cref{fig:ppr_identity}(d) and
\Cref{def:gadget}).
At the end of this stage, the circuit has been reduced to a sequence of non-Clifford PPRs followed by a Clifford frame update at the end.

\subsection{Stage 2: Scheduling and Resource Allocation}
\label{sec:stage2}
\label{sec:dag}
\label{sec:factories}

{\small\textbf{Step 4: Dependency graph and slot windows.}} Picking up from the previous stage, the compiler receives a group of non-Clifford PPRs at the beginning of the circuit.
Since they constitute the expensive part of the circuit (i.e., they require magic states), we perform scheduling on the T-like PPRs.
The execution sequence of PPRs depends on their commutation relations.
If two PPRs commute, then, in principle, they can be implemented in parallel.
On the other hand, if two PPRs anticommute, their order matters, and we must implement the earlier one first.
We encode these ordering constraints into a directed acyclic graph (DAG) \cite{itoko2020scheduling, guerreschi2018two, chen2024bqa}, with each node of the graph representing a T-like PPR and an edge $i \to j$ from node $i$ to $j$ added whenever PPR $i$ comes before PPR $j$ and the two anticommute.
We run the T-like PPRs in time steps called \emph{slots}, and all PPRs in a slot can be applied at the same time.
By the ordering constraint, two PPRs can share a slot only if they commute.

Within this graph formalism, the task of packing multiple commuting PPRs into the same cycle, while preserving their causal order from the original circuit, is equivalent to topological sort \cite{kahn1962topological} on a directed graph.
The total number of packed layers in our circuit is given by the length of the longest dependence chain after topological sort.
Performing the sort takes $O(N_T^2)$ time.
We present the topological sort algorithm along with an example in \cref{app:topo_sort}.

\label{sec:kahn}
{\small\textbf{Step 5: Scheduling under magic-state supply.}} Topological sorting can lead to multiple solutions, i.e., schedules, where each differs in the set of PPRs sharing a slot, which impacts their surgery cost.
Hence, we generate several candidate solutions and let Step~6 select the best of those schedules.
We employ a modified Kahn topological sort \cite{kahn1962topological}, which deterministically explores topological orderings and is controlled by an integer $K$ that upper bounds the number of distinct schedules generated.

Each T-like PPR consumes one magic state, so the schedule is constrained by how quickly these states are produced.
We model the production of magic states as $F$ identical factories running in sync, each supplying one magic state every $p$ cycles \cite{litinski2019magic, o2017quantum}, so a batch of $F$ new states arrives at times $0, p, 2p,\ldots$, corresponding to an average throughput of $F/p$ magic states per cycle.
Such a periodic supply is realized either by synchronized factories or by introducing a buffer between the factories and the quantum processor to regularize asynchronous or probabilistic state production.
This allows us to model different state-preparation protocols, including magic-state distillation and cultivation \cite{gidney2024magic}, at the level of their effective supply rates.
We assume that unused magic states from a delivered batch cannot be carried over to subsequent batches.

A slot with more PPRs than factories therefore cannot be measured all at once.
If $C_j$ is the set of T-like PPRs in slot $j$ and $|C_j| > F$, the slot is split into $\lceil |C_j|/F \rceil$ \emph{sub-batches} of at most $F$ PPRs, one per supply cycle.
The period $p$ also sets how much idle time is left between two incoming factory batches, which we use in Step~6.
A sub-batch containing multiple commuting T-like PPRs can be implemented in parallel, using the magic-state gadget in Fig 2(d).
Thus, each PPR within a sub-batch is converted into its magic-state gadget consisting of PPMs and feed-forward corrections.
By the principle of deferred measurement \cite{nielsen2010quantum}, we defer the feedforward corrections of all PPRs to the end of the sub-batch.
After this step, in each sub-batch, we now have a set of mutually commuting PPMs that we call a \emph{clique}.
All PPMs of a sub-batch are measured jointly by QLDPC code surgery~\cite{gj8x-n5gg}, and each member $P_\ell$ is measured together with its own magic-state ancilla $a_\ell$, as $M_\ell = P_\ell \otimes Z_{a_\ell}$.
The cost of this joint measurement depends on how the supports of the member PPMs overlap.

We represent cliques with a binary matrix by writing each Pauli, up to phase, as $P_\ell = X^{h_{x,\ell}} Z^{h_{z,\ell}}$, where the bit vectors $h_{x,\ell}, h_{z,\ell} \in \mathbb{F}_2^n$ mark the qubits on which $P_\ell$ has an $X$ part or a $Z$ part ($Y$ has both).
A clique of $k$ members then has the check matrix $H = [H_x \mid H_z] \in \mathbb{F}_2^{k \times 2(n+k)}$, with one row per member and $X$ and $Z$ columns for each data and ancilla qubit:
\begin{equation}
    (H_x)_\ell = [\,h_{x,\ell}\mid 0\,], \qquad
    (H_z)_\ell = [\,h_{z,\ell}\mid e_\ell\,].
    \label{eq:clique_H}
\end{equation}
The unit vector $e_\ell \in \mathbb{F}_2^k$ puts a single $Z$ on member $\ell$'s own ancilla, so the ancilla columns are $0$ in $H_x$ and the identity $I_k$ in $H_z$ (example can be found in the Appendix~\ref{app:check_matrix}).

Following Cowtan \textit{et al.}~\cite{gj8x-n5gg}, which proposes a method to measure multiple commuting Pauli operators
at once by QLDPC code surgery, we sort cliques into four tiers by how their
members overlap; more complex overlaps need more costly surgery. We write row
$i$ of $H$ as $(u_i \mid v_i)$, its $X$ part and its $Z$ part respectively.

\begin{definition}[Clique tier]
\label{def:clique_tier}
A commuting clique is assigned the lowest tier whose criterion it meets.
Counting data and ancilla qubits alike, the criteria are:
Tier~0 (disjoint): no qubit is acted on by more than one member.
Tier~1 (qubit-wise commuting): on every qubit, all members acting there apply
the same Pauli or identity.
Tier~2 (symplectically regular): $u_i \cdot v_j = 0 \pmod{2}$ for all
$i \ne j$.
Tier~3: any other commuting clique.
\end{definition}
Regularity is a stricter condition than commutation, which only requires $u_i \cdot v_j + u_j \cdot v_i = 0 \pmod{2}$.
For example, two members that overlap only in a $Y$ on one qubit commute and meet the Tier~1 criterion, however, they are not regular.
Table \Ref{tab:clique_tier_examples} shows an example for this classification.

\begin{table}[!htb]
\centering
\small
\setlength{\tabcolsep}{5pt}
\renewcommand{\arraystretch}{1.1}
\begin{tabular}{|c|c|c|c|}
\hline
\textbf{Tier} & \textbf{Two-member clique}
& $\boldsymbol{t}$ & $\boldsymbol{T}$ \\
\hline
0 & $\{X_1I_2, I_1X_2\}$ & 2 & 2 \\
\hline
1 & $\{Y_1I_2, Y_1X_2\}$ & 2 & 3 \\
\hline
2 & $\{X_1X_2, Z_1Z_2\}$ & 2 & 4 \\
\hline
3 & $\{X_1Z_2, Z_1X_2\}$ & 2 & 4 \\
\hline
\end{tabular}
\caption{Examples of two-member commuting cliques
in each tier. Subscripts indicate qubit indices. Here, $t$ denotes
the number of distinct active qubits, while $T$
is the sum of the Pauli weights of all clique members.}
\label{tab:clique_tier_examples}
\end{table}
Let $d$ be the code distance. Let $t$ be the number of qubits the clique acts
on, and $T$ its total Pauli weight, that is, the number of non-identity
entries summed over all members; both include ancillas. With the logarithmic
factor $\Gamma(x,d) = \log_2(1+x) + \log_2^3(1+d)$, the surgery space cost of
a tier-$\tau$ clique, in logical-qubit $\times$ EC-cycle units, is~\cite{gj8x-n5gg}
\begin{equation}
    S_\tau =
    \begin{cases}
        t\, d\, \Gamma(t,d), & \tau = 0,\\
        T\, d\, \Gamma(T,d) + c_\tau\, t, & \tau = 1, 2, 3,
    \end{cases}
    \label{eq:space_cost}
\end{equation}
with $(c_1, c_2, c_3) = (0, 1, 2)$. Measuring a tier-$\tau$ clique takes $\alpha_\tau d$ EC cycles,
with $\alpha_\tau = 1, 1, 2, 4$ for $\tau = 0, 1, 2, 3$, respectively.
The above cost function is a special case of the Cowtan model~\cite{gj8x-n5gg}, where we substitute their physical weight parameter $\omega$ with the code distance $d$, to make our model agnostic to the code representation, and utilize the fact that $\omega\ge d$.
Sub-batches are measured one after another, in slot order.
Each starts at a supply time and lasts $\alpha_\tau d$ EC cycles. The \emph{makespan} of a circuit is defined as the total running time of the circuit. At the end of this stage, we have a sequence of sub-batches satisfying the magic-state factory constraint in each supply cycle.
These sub-batches, with their tiers and costs, are the input to Step~6.

\subsection{Stage 3: Slack-Aware Optimization}
\label{sec:stage3}
\label{sec:qldpc}

{\small\textbf{Step 6: Slack-aware canonicalization.}} The output from the previous stage exploits the schedule freedom of the circuit given a magic-state supply trace. Building on that, we now exploit the representation degree of freedom of the circuit by representing each sub-batch in a different basis. We achieve this by conjugating the sub-batch with Cliffords on both sides, aiming to reduce its Pauli weight. A tier-$\tau$ sub-batch
takes $\alpha_\tau d$ EC cycles. Its last supply period is therefore busy for
$r = \alpha_\tau d \bmod p$ cycles and idle for the remaining $p - r$. We use
this idle time to implement a Clifford circuit $C$. $C$ is applied before the
measurements and undone by $C^\dagger$ after them. It changes the Pauli basis
in which the batch is measured, and possibly its tier. It adds no time as long
as $C$ and $C^\dagger$ together fit into the idle window.
One layer of Clifford gates takes $d$ EC cycles, so each qubit can afford a depth of
\begin{equation}
    D_{\rm budget} =
    \begin{cases}
        \left\lfloor \dfrac{p - r}{2d} \right\rfloor, & r \ne 0,\\[6pt]
        0, & r = 0.
    \end{cases}
    \label{eq:budget}
\end{equation}
Here $r = 0$ means the batch fills its supply periods exactly, leaving no idle time.

In the previous stage, we represented a clique in terms of its check matrix $H$.
A \emph{row operation} on $H$ replaces one clique member by its product with another.
As the clique members commute, the joint measurement of a clique depends only on the generators of these measurements, and not on the particular members.
Replacing $H$ by $AH$ for any invertible $A \in GL(k,\mathbb{F}_2)$ (binary symplectic matrix) therefore gives the same distribution of measurement outcomes.
These outcomes are decoded with the same $A$.
Row operations are free in terms of temporal cost as they are generator level restructuring, and only change the representation degree-of-freedom of the clique.
On the other hand, a \emph{column operation} $H \mapsto H B$ is a physical Clifford gate on the data qubits before measurement.
When $B = H_q$ (i.e., the Hadamard on qubit $q$) swaps columns $x_q$ and $z_q$, while $B = S_q$ sets $z_q \mathrel{\oplus}= x_q$, and $B = \mathrm{CNOT}(c \to t)$ sets $x_t \mathrel{\oplus}= x_c$ and $z_c \mathrel{\oplus}= z_t$ \cite{aaronson2004improved}.
While row operations are free, the idle time does set a depth budget (\cref{eq:budget} for column operations.
Step~6 aims to use row and column reduction within the budget to transform each member of the clique to a $Z$-type logical operator supported on a unique data qubit ($q_r$) and any ancillas that the row operations bring in:
\begin{equation}
    C\, G_r\, C^\dagger = Z_{q_r} \otimes Z^{(r)}_{\rm anc}, \qquad r = 0, \ldots, k-1.
    \label{eq:canon_goal}
\end{equation}
This step systematically reduces the overlap among the PPMs in a sub-batch, which reduces the Pauli-weights $t$ and $T$ (\Cref{tab:clique_tier_examples}), and directly impacts the surgery space overhead.
The algorithm used in this step is described in Appendix~\ref{app:canon}.

We use a fast, greedy heuristic search to perform multiple trajectories of row and column reduction on the same check matrix $H$.
Each trajectory leads to a different representation of the same clique, thus a different surgery cost due to difference in the Pauli-weights of the clique members.
We select the representation which leads to lowest surgery cost. 

After running Step~6 on every candidate schedule coming from Step~5, we keep the schedule whose sub-batches have the lowest total space $\sum S_\tau$.

\label{sec:routing_method}
\label{sec:routing}
{\small\textbf{Routing-aware variant.}} The cost model so far ignores physical location of qubits.
On a modular architecture, a measurement whose qubits span two or more modules must use an inter-module link.
Let $\mu: \{0,\ldots,n-1\} \to \{1,\ldots,M\}$ be the mapping from qubits to modules.

For a clique matrix $H$ and a Clifford circuit $C$, we count two quantities.
Let $\mathrm{supp}(H_r)$ correspond to the set of qubits (support) on which the $r$th member of clique $H$ is applied.
Then the expression
\begin{equation}
    R_{\rm meas}(H) = \sum_{r=1}^{k} \big(|\mu(\mathrm{supp}_{\rm data}(H_r))| - 1\big),
    \label{eq:rmeas}
\end{equation}
counts the number of inter-module crossings in the clique $H$.
The second quantity,
\begin{equation}
    R_{\rm circ}(C) = \#\{\mathrm{CNOT}(u,v) \in C : \mu(u) \ne \mu(v)\},
    \label{eq:rcirc}
\end{equation}
counts the number of CNOTs in $C$ that cross modules (since $H$ and $S$ gates act on one qubit they never reach across modules).
For $M = 2$, $R_{\rm meas}$ is simply the number of members that cross modules.
$R_{\rm meas}$ depends only on the current $H$ and can vary during canonicalization, while $R_{\rm circ}$ only grows as gates are added.

In the routing-aware variant, the greedy pass stays the same, but its objective and its depth counting change.
For each sub-batch, we pick the trajectory that minimizes
\begin{equation}
    \mathcal{C} = S_\tau(H) + \lambda\, S_0 \big[R_{\rm meas}(H) + 2R_{\rm circ}(C)\big].
    \label{eq:routing_objective}
\end{equation}
Here $S_0$ is the surgery space cost of the sub-batch before canonicalization (Step~6), and $\lambda$ is a hyperparameter signifying the cost of one
inter-module crossing. The factor 2 counts each crossing CNOT twice, once in $C$ and once in $C^\dagger$. When $\lambda = 0$ we recover the routing-blind choice above.

An inter-module CNOT is slower than an intra-module CNOT and we capture this effect with the hyperparameter $\beta$ (i.e. inter-module CNOTs are $\beta$ times slower than intra-module).
A clique whose measurements cross modules ($R_{\rm meas} > 0$) is also slower than an intra-module clique, i.e., its tier time becomes $\beta\alpha_\tau$ instead of $\alpha_\tau$.
Since such clique measurements take longer, their canonicalization budget is also modified through $r$ in \Cref{eq:budget}.

While measurements spanning multiple modules may require additional communication time, we assume a uniform latency penalty for nonlocal measurements.
The additional resource cost of spanning multiple modules is accounted for through $R_{\rm meas}(H)$ in \Cref{eq:routing_objective}.
This simplification is sufficient to distinguish local and nonlocal measurements in the two-module architecture considered in this work.

On actual hardware, the values of $(\lambda,\beta)$ depend on the interconnect topology (i.e. serial or parallel topology) and the physical implementation of inter-module operations \cite{v9ln-c4v2,PRXQuantum.4.020321,PhysRevA.89.022317}.
Here, we use uniform values of these parameters to systematically study the compiler's sensitivity to interconnect costs.
Thus, at the end of this stage, our compiler selects the schedule which co-optimizes both the depth and the surgery space overhead.
\section{Results}
\label{sec:eval}

Now we evaluate the compiler on three questions. 
\begin{itemize}
    \item How much logical depth does
schedule freedom recover? 
\item How much surgery space does representation freedom
recover, and what controls it? 
\item How do the factory regime and a modular
interconnect shape the resulting trade-offs?
\end{itemize} 
Depth and space are reported as
relative reductions against baselines that each isolate a single pipeline stage. In this way every gain can be attributed to a specific degree of freedom.

\begin{figure*}[htbp]
    \centering
    \includegraphics[width=\textwidth]{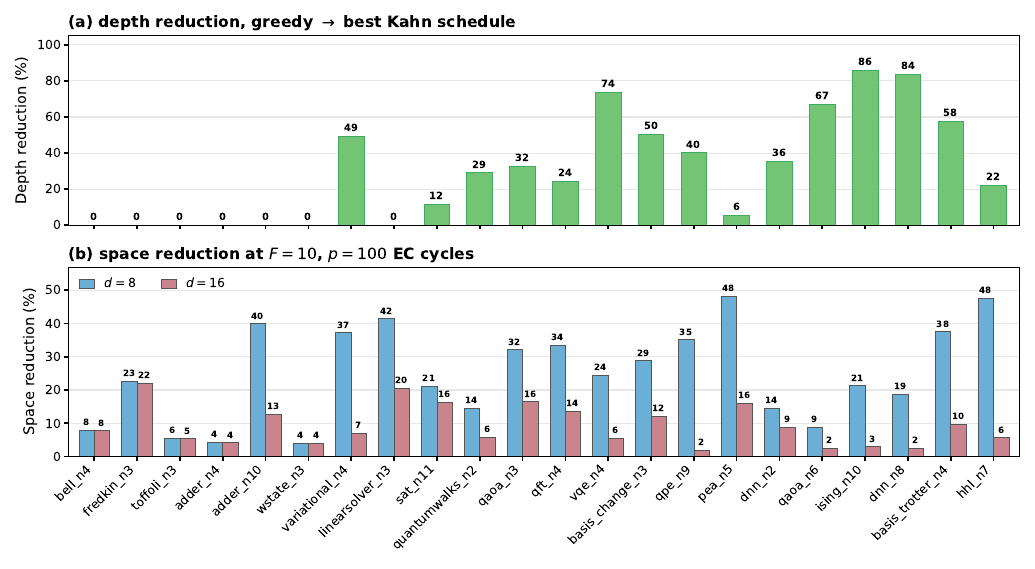}
    \caption{Depth and space reduction for the 22 small-tier QASMBench circuits
    (2 to 11 qubits). (a)~$\Delta_{\rm depth}$ (\Cref{eq:depth_reduction}). (b)~$\Delta_{\rm space}$
    (\Cref{eq:space_reduction}) at $F{=}10$ factories and period $p{=}100$ EC
    cycles, for code distance $d{=}8$ (blue) and $d{=}16$ (rose). Other factory
    regimes, tiers, and FTCircuitBench are shown in the Appendix~\ref{app:results}}
    \label{fig:small_tier}
\end{figure*}

\subsection{Benchmarks and Methodology}
\label{sec:benchmarks}
\label{sec:qasmb}

We use QASMBench~\cite{li2023qasmbench} in its three size tiers: 22 small
circuits (2 to 11 qubits), 14 medium circuits (11 to 27 qubits), and 28 large
circuits (28 to 433 qubits).
The tiers cover arithmetic circuits (\texttt{adder}, \texttt{multiplier}), the quantum Fourier transform, Ising evolution, quantum $k$-nearest neighbours (\texttt{knn}), state preparation, quantum generative adversarial networks (\texttt{qugan}), and the swap test, among other circuit families.

To probe the workloads that dominate fault-tolerant applications, we include 11 Hamiltonian-simulation circuits from FTCircuitBench~\cite{harkness2026ftcircuitbench}: Ising, Heisenberg, and Fermi-Hubbard models on 1D and 2D lattices, with 9 to 64 qubits and five Trotter steps.
All circuits enter the compiler in the gridsynth-transpiled Clifford+$T$ form of \Cref{sec:transpile}.
\Cref{tab:qasmbench_circuits} lists the qubit counts, $T$-counts, and gate counts.

The steps applied by each method are listed in \Cref{tab:methods}.
The depth baseline is a greedy left-to-right parallelizer that places each T-like PPR into the current slot if it commutes with every rotation already there and opens a new slot otherwise, without constructing the dependency graph.
With $N_{\rm greedy}$ and $N_{\rm Kahn}$ the slot counts of the greedy schedule and of the graph-based scheduler respectively, we define depth reduction by: 
\begin{equation}
    \Delta_{\rm depth} \;=\; 1 - \frac{N_{\rm Kahn}}{N_{\rm greedy}}.
    \label{eq:depth_reduction}
\end{equation}
The space baseline is set with the same schedule before canonicalization Step~6.
We define space reduction by:
\begin{equation}
    \Delta_{\rm space} \;=\; 1 - \frac{\mathrm{cost}_{\rm selected}}{\mathrm{cost}_{\rm initial}},
    \label{eq:space_reduction}
\end{equation}
where $\mathrm{cost}$ is the total surgery space $\sum S_\tau$ of the sub-batches (\Cref{eq:space_cost}).
Within this methodology, $\Delta_{\rm depth}$ and $\Delta_{\rm space}$ isolate the schedule and representation freedoms of the compiler, respectively.

\begin{table}[H]
\centering
\caption{Pipeline steps applied by each evaluated method.}
\label{tab:methods}
\resizebox{\linewidth}{!}{%
\begin{tabular}{llll}
\toprule
Step & \makecell[l]{Greedy\\(depth base.)} & \makecell[l]{Pre-canon.\\(space base.)} & \textbf{Ours} \\
\midrule
1.\ Transpilation            & \checkmark                  & \checkmark   & \checkmark \\
2.\ PPR expansion            & \checkmark                  & \checkmark   & \checkmark \\
3.\ Frame update             & \checkmark                  & \checkmark   & \checkmark \\
4.\ Graph-based scheduler & $\times$                    & \checkmark   & \checkmark \\
5.\ Scheduling               & greedy              & DAG & DAG \\
6.\ QLDPC canon.             & $\times$                    & $\times$     & \checkmark \\
\bottomrule
\end{tabular}}
\end{table}

The small and medium tiers are run at $(F,p)\in\{4,10\}\times\{50,100\}$~EC cycles, and the large tier and FTCircuitBench at $F{=}10$ and $p\in\{50,100\}$.
All tiers are run at code distances $d\in\{8,16\}$, with $N_{\rm seeds}{=}17$ canonicalization seeds (9 deterministic and 8 random) per sub-batch.
To systematically study the dependence of compiler performance on the magic-state supply parameters $(F,p)$, we perform factory sweeps using one representative circuit per QASMBench tier, \texttt{sat\_n11}, \texttt{qram\_n20}, and \texttt{multiplier\_n45}, over $(F,p)\in\{1,4,6,8,10\}\times \{20,40,\ldots,120\}$ at $d{=}8$.

These periods are set by the cost of magic-state preparation. Litinski reports
run times of $18$ to $43$ EC cycles for single-level 15-to-1 magic state distillation, and
of $68$ to $157$ EC cycles for the two-level distillation protocols that reach output errors
of $10^{-10}$ and below \cite{litinski2019magic}.
The two periods used throughout this paper, $p{=}50$ and $p{=}100$, therefore sit close to the single-level and two-level protocol costs respectively, and the sweep from $20$ to $120$ EC cycles covers both regimes.
Recent advances in preparation schemes, including zero-level distillation \cite{itogawa2025efficient} and magic-state cultivation \cite{gidney2024magic}, report a substantially lower space-time cost per state, and correspond to the shorter periods of the sweep.

We choose $F$ relative to the clique sizes of the
benchmarks. Averaged over the benchmark circuits, the clique size is approximately two T-like PPRs in the small tier and FTCircuitBench, and seven in the medium and large tiers. A clique larger than $F$ is split into sub-batches, so $F{=}4$
splits the typical clique of the medium and large tiers, while $F{=}10$ exceeds
it in every set. The sweep values $F \in \{1,4,6,8,10\}$ allows us to evaluate different circuits in magic-scarce as well as magic-abundant regimes.

\subsection{Depth Reduction: \texorpdfstring{$\Delta_{\text{depth}}$}{Delta depth}}
\label{sec:depth_results}
We identify two main trends in the depth reduction achieved
by exploiting the schedule degree of freedom
(\Cref{fig:small_tier}(a)).

(i) Depth reduction increases with circuit size.
The mean reduction grows from $30\%$ in the small tier to
$48\%$ and $70\%$ in the medium and large tiers, respectively.
This trend can be understood from the limitations of the
greedy parallelizer, which can only append rotations to its
most recent slot. A rotation that commutes with everything
issued since an earlier slot is still forced into a new slot
as soon as it anticommutes with the current slot. Longer
circuits can accumulate more such blocked rotations,
explaining the increasing gap between the greedy and
graph-based schedules.

(ii) Depth reduction depends on circuit structure.
Seven small circuits (\texttt{bell\_n4}, \texttt{fredkin\_n3},
\texttt{toffoli\_n3}, and four others) achieve
$\Delta_{\rm depth}=0$: their T-like rotations are fully
serial or maximally parallel, leaving no room for reordering. Similarly, the
\texttt{multiplier} family shows consistently low reductions
across sizes: $3.8\%$ (\texttt{multiplier\_n45}) and $2.8\%$
(\texttt{multiplier\_n75}), reflecting its carry-propagation
chain of nearly-serial T gates. At the other extreme,
\texttt{ising\_n10} reaches $86.1\%$ in the small tier, while
the \texttt{ising}, \texttt{knn}, and \texttt{swap\_test}
families in the large tier achieve $95.6$-$99.7\%$
reduction, benefiting from the regular, commuting-block structure of their T-like rotations. We see similar dependence on the circuit structure for the FTCircuitBench circuits. Example: for the Ising model, 2D lattices gain more than 1D chains of the same size: $61.1\%$ against $41.8\%$ at 9 qubits, and $81.9\%$ against $49.9\%$ at 36 qubits.

Overall, the depth reduction achievable by exploiting schedule freedom depends on both circuit size and its underlying commutation structure and is always non-negative. This implies that our compiler is able to effectively utilize the schedule degree of freedom of the circuits, thereby achieving reduction in the circuit depth. Per-circuit depth reductions for the medium and large tiers and for FTCircuitBench can be found in the Appendix~\ref{app:depth}.

\subsection{Space Reduction: \texorpdfstring{$\Delta_{\text{space}}$}{Delta space}}
\label{sec:space_results}

Canonicalization and generator restructuring (Step~6) explore the representation
degree of freedom of the circuit: each sub-batch is rewritten into a logically
equivalent set of PPMs with a lower surgery cost, while its schedule stays
fixed. Because the pipeline is modular, the same circuit can be canonicalized
under different factory regimes $(F,p)$, code distances $d$, and surgery cost
models. This lets us separate how each of these factors, and the structure of
the circuit itself, controls the reduction.
 We identify four main trends in the space reduction
achieved through representation optimization
(\Cref{fig:small_tier}(b)).

(i) Factory idle time governs space reduction. When factory idle time is large (i.e., a large Clifford-depth budget),
canonicalization reduces the surgery space by $19$-$25\%$ on
average at $(p,d){=}(100,8)$, whereas the reduction is only
$1$-$3\%$ at $(p,d){=}(50,16)$. The factory period $p$ and the
code distance $d$ affects the space reduction almost entirely through
the Clifford-depth budget $D_{\rm budget}$ (\Cref{eq:budget}),
which grows roughly as $p/2d$. Two regimes with the same budget,
such as $(p,d){=}(50,8)$ and $(100,16)$, give the same reduction
for every circuit, even though their sub-batch durations differ
by a factor of two.

(ii) Smaller sub-batches are easier to canonicalize.
Four factories give a slightly higher reduction than that given by ten factories, because $F$ bounds
the number of rotations in a sub-batch. Smaller sub-batches
can reach their canonical form within a given depth budget,
whereas larger ones may require additional Clifford layers
for full canonicalization. The factory sweeps of
\Cref{sec:regime_sensitivity} show the same effect over a
wider range of $F$.

(iii) Space reduction depends on the circuit structure.
At a fixed factory and code regime, the reduction depends strongly on the
circuit: at $(F,p,d){=}(10,100,8)$ it ranges from $2\%$ to $48\%$ of the
surgery space. At this regime the mean reduction decreases mildly with
circuit size across the QASMBench tiers, from $25\%$ (small) to $22\%$
(medium) and $19\%$ (large), while the Hamiltonian-simulation circuits
(FTCircuitBench) reach $22\%$ on average, close to the medium tier. This is consistent
with the factory sweeps below, where larger benchmark circuits
require a longer supply period before canonicalization
saturates.

(iv) Space reduction depends on the topologically sorted schedule.
Further all Kahn candidates have the same minimum logical depth,
but they group the rotations into different sub-batches,
which canonicalize to different surgery costs. For most
circuits, the best and worst candidates differ by only a
few percent, and on the Hamiltonian-simulation circuits by
at most $6\%$. For a few QASMBench circuits, however, picking
the best candidate saves up to $31\%$ of the surgery space,
at no cost in logical depth (\Cref{sec:kahn}).

Thus, just as the compiler exploits the schedule degree of
freedom to reduce depth, it exploits the representation degree
of freedom to reduce surgery space. The choice of schedule
also determines the extent to which representation freedom
can be exploited, motivating the co-optimization of these
two degrees of freedom. Since the Clifford layers fit within
the idle part of each supply period, the space savings do
not increase the makespan under the assumed supply model.
Per-circuit space reductions for all benchmark sets and
factory regimes can be found in the Appendix~\ref{app:space}.

\subsection{Factory Regime and Space-Makespan Trade-off}
\label{sec:regime_sensitivity}
\label{sec:pareto}

\begin{figure}[htbp]
    \centering
    \includegraphics[width=\columnwidth]{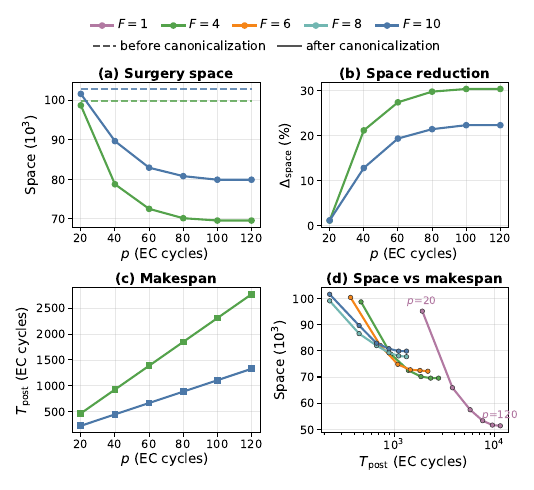}
    \caption{Factory sweep for \texttt{qram\_n20} (medium tier), $d{=}8$.
    (a)~Surgery space before (dashed) and after (solid) canonicalization,
    (b)~space reduction $\Delta_{\rm space}$, and (c)~post-canon makespan,
    against the factory period $p$ for $F \in \{4,10\}$. (d)~Surgery space
    against post-canon makespan for $F \in \{1,4,6,8,10\}$ (logarithmic axis);
    along each curve $p$ increases from 20 to 120~EC cycles.
    Sweeps for \texttt{sat\_n11} and \texttt{multiplier\_n45} can be found in the Appendix~\ref{app:sweeps}.}
    \label{fig:sweep1d}
\end{figure}

\begin{figure}[htbp]
    \centering
    \includegraphics[width=\columnwidth]{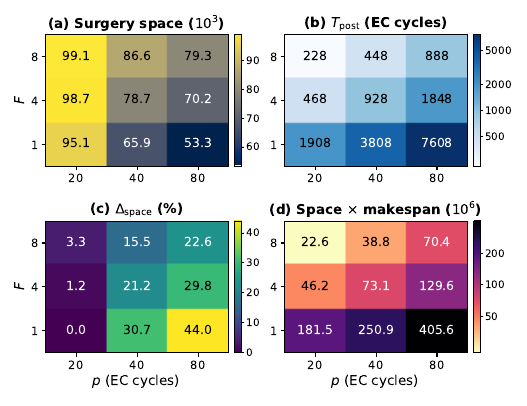}
    \caption{Factory sweep for \texttt{qram\_n20} at
    $(F,p) \in \{1,4,8\} \times \{20, 40, 80\}$, $d{=}8$: (a)~surgery space,
    (b)~post-canon makespan, (c)~space reduction, and (d)~space $\times$
    makespan; (b) and (d) use logarithmic colour scales. The full $5 \times 6$
    grid for \texttt{sat\_n11} and \texttt{multiplier\_n45} can be found in the Appendix~\ref{app:sweeps}.}
    \label{fig:heatmap2d}
\end{figure}

The factory sweeps show how the space reduction and the makespan depend on the
number of factories $F$ and the period $p$ (\Cref{fig:sweep1d,fig:heatmap2d} for
\texttt{qram\_n20}).
The sweeps for \texttt{sat\_n11} and
\texttt{multiplier\_n45} can be found in Appendix~\ref{app:sweeps}.

As the period grows, we observe that the compiler passes through three regimes. At $p{=}20$
the Clifford depth budget is zero for every tier, so no Clifford layer fits and
the reduction is close to zero. As $p$ grows, the budget reaches a
few layers and the reduction rises steeply, then saturating once the budget
is large enough to bring every sub-batch to its canonical form. This happens
near $p{=}80$ for \texttt{sat\_n11} and $p{=}100$ for \texttt{qram\_n20}, while
\texttt{multiplier\_n45}, whose sub-batches are larger, is still improving at
$p{=}120$. Larger circuits therefore need a longer period to saturate.

The space reduction is largest with a low number of factories, where every sub-batch holds few
rotation. It decreases as factories are
added, steadily for \texttt{qram\_n20} and \texttt{multiplier\_n45}, and only
slightly for \texttt{sat\_n11} beyond four factories. The makespan behaves in
the opposite way. It grows linearly with $p$, because every sub-batch occupies
at least one supply period, and it falls as factories are added. For \texttt{qram\_n20} the
makespan does not improve from eight to ten factories, because its schedule is
no longer limited by the magic-state supply.

Panel (d) of \Cref{fig:sweep1d} shows the tradeoff between space and makespan. Along each curve of fixed $F$, a longer period
first lowers the space steeply and then stops helping once the reduction
saturates. Beyond this knee, a longer period only costs time. Fewer factories
lower the space further, but at a steep price in makespan. The space-time
product (\Cref{fig:heatmap2d}(d)) is smallest at the shortest period, $p{=}20$, with eight or ten factories, for all three circuits. Although slower factories provide more idle time for canonicalization, the resulting space reduction does not fully compensate for the increase in makespan in the regimes studied here. Rather, canonicalization mitigates
the space-time overhead associated with slower magic-state supply by utilizing otherwise idle computational resources. The slower the factories, the more idle time is utilized by the canonicalization step leading to a smaller surgery footprint.

Thus, the modular nature of our compiler allows to examine trade-offs between various factory and code parameters, and may help decide operating points for circuit given different factory and code regimes.

\subsection{Routing-Aware Canonicalization}
\label{sec:routing_results}

On modular hardware, an operation between modules costs more than a local one,
in both time and space (\Cref{sec:routing_method}). The slowdown parameter $\beta$ sets
the time overhead: an inter-module operation is $\beta$ times slower than a
local one, so a cross-module CNOT and a measurement that crosses modules runs $\beta$ times longer than their local counterparts. The weight $\lambda$
sets the space overhead: in the objective of \Cref{eq:routing_objective}, each
inter-module crossing adds $\lambda$ times the sub-batch's initial surgery cost.
With $\lambda{=}0$, the inter-module crossings cost no extra space and the compiler ignores routing cost, whereas a larger $\lambda$ makes it prefer module-local representations.

We test this on a two-module machine, with the data qubits split into contiguous halves. For the selected value of factory config, and routing hyperparameters, the slow interconnect raises the surgery space by 6 to $24\%$ on average,
because cross-module CNOTs no longer fit in the Clifford budget. The routing aware compiler, in turn, shortens the makespan by 10 to
$17\%$ on the small and medium tiers, because fewer measurements cross the slow
link. 

\begin{figure}[htbp]
    \centering
    \includegraphics[width=\columnwidth]{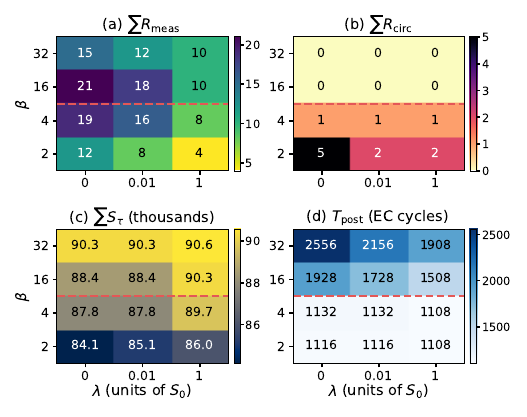}
    \caption{Routing-aware canonicalization for \texttt{qram\_n20} (two modules,
    $F{=}10$, $p{=}100$, $d{=}8$) with the objective of
    \Cref{eq:routing_objective}, as a function of the link weight $\lambda$
    (columns) and the inter-module slowdown $\beta$ (rows). (a)~Inter-module PPM
    links $\sum R_{\rm meas}$, (b)~inter-module CNOTs $\sum R_{\rm circ}$,
    (c)~surgery space $\sum S_\tau$, and (d)~post-canon makespan $T_{\rm post}$.
    Above the dashed line no cross-module CNOT fits in the Clifford budget.
    \texttt{sat\_n11} and \texttt{multiplier\_n45}, at $p{=}50$ and $p{=}100$,
    can be found in the Appendix~\ref{app:routing}.}
    \label{fig:routing_medium}
\end{figure}

The $(\beta,\lambda)$ maps of \Cref{fig:routing_medium} show the various
trends, and the maps for \texttt{sat\_n11} and \texttt{multiplier\_n45} can be found in the Appendix~\ref{app:routing}. The heatmap is a grid on $\beta$-$\lambda$ space, where each number in the grid cell ($i$) shows the corresponding value the compiler selects for that interconnect cost ($\beta_{i},\lambda_{i}$). Thus, $\lambda=0$ on this map implies that our compiler is routing-unaware.
From the heatmaps, we see that as $\lambda$ increases (i.e. inter-module operations become more space-expensive), compiler optimizes and selects for schedules with lower number of inter-module measurements ($\sum{R_{\text{meas}}}$) and inter-module CNOTs ($\sum{R_{\text{circ}}}$) used for canonicalization in the step~6 of our compiler. This holds true even when inter-module operations become more time expensive (i.e. as $\beta$ increases). As the value of $\beta$ increases, the compiler is able to fit fewer inter-module operations within the same depth budget. 

With respect to both parameters, $\beta$ and $\lambda$, we see that as inter-module operations become more expensive compared to the local operations, Step 6 systematically steers the circuit schedules towards local operations, and wins in optimizing the total cost function.
This demonstrates that the routing aware extension of our compiler is capable of improving circuit overheads for modular architectures.
\section{Conclusion}
\label{sec:conclusion}
We constructed a compiler for fault-tolerant quantum computation that accounts for both QLDPC code-surgery costs and the timing constraints imposed by magic-state supply.
The compiler translates a Clifford+$T$ circuit into Pauli-based computation and exploits two degrees of freedom: \textit{scheduling} and \textit{representation}.
First, it uses commutation relations among Pauli product rotations to expose parallelism and reduce logical depth, while respecting their causal dependencies and the available magic-state supply.
Second, it rewrites each batch of commuting Pauli product measurements into an equivalent representation to reduce its surgery cost.
This combines generator recombination, which requires only classical processing of measurement outcomes, with Clifford basis changes implemented on the quantum processor.
The Clifford circuits and their inverses are constrained to fit within the idle time imposed by magic-state generation, allowing the compiler to reduce surgery cost without extending the schedule.

We combine these techniques in a three-stage compiler, as depicted in \cref{fig:pipeline}.
We evaluate it on 63 QASMBench circuits and 11 Hamiltonian-simulation circuits from FTCircuitBench.
Relative to a greedy parallelizer, the dependency-graph scheduler achieves mean logical-depth reductions ranging from $30\%$ in the small QASMBench tier to $70\%$ in the large tier, and $60\%$ on the Hamiltonian-simulation circuits.
We find that arithmetic circuits such as multipliers gain little from our scheduling strategy, while circuits built from layers of commuting rotations, such as Ising, quantum k-nearest-neighbour, and swap-test circuits, undergo substantial depth reductions.
With ten factories, a factory period of $100$ EC cycles, and code distance $d=8$, canonicalization reduces surgery space by $19$--$25\%$ on average across the benchmark sets, relative to the same schedules before canonicalization, without increasing makespan.

We also extend our compiler to modular architectures by accounting for the additional space and time costs of inter-module measurements and Clifford gates. These costs guide canonicalization toward representations that require fewer inter-module operations, while limiting the Clifford circuits to the available idle time. In our two-module benchmarks, this routing-aware canonicalization reduces makespan by 10–17\% on average for the small and medium QASMBench tiers, compared with routing-blind canonicalization on the same hardware.

Our compiler can also help assess how many magic-state factories are useful for a given workload.
By varying the factory count at a fixed production period, we can identify when adding factories no longer shortens execution.
For example, in our \texttt{qram\_n20} sweep, increasing the factory count from eight to ten gives no further improvement in makespan because the schedule is no longer limited by magic-state supply.
These comparisons can guide how much hardware to allocate to magic-state production when combined with a model of the factory footprint.

There are several directions for future work building on our compiler. A more detailed cost model could account explicitly for the layouts of surgery ancillas and the resources needed to route operations between modules. In our current model, high-weight and higher-tier cliques can always be measured in parallel at a higher space cost, so generator recombination and canonicalization yield only space savings. On hardware with a fixed surgery-space budget, however, batches exceeding the space cap would have to be serialized across additional rounds, meaning that reducing operator weights through canonicalization and generator recombination could also reduce logical depth by fitting more measurements into each parallel batch.
The compiler could also be extended to use transversal logical gates when supported by the code.
Another direction is to allow the canonicalization depth budget to exceed the idle time between magic-state deliveries. This would allow us to study canonicalization in architectures where magic-state supply leaves little idle time, including those using improved preparation methods such as magic-state cultivation \cite{gidney2024magic}. 
Deeper Clifford circuits may reduce surgery space or measurement time, but also take longer to execute. The compiler could further be extended to accommodate alternative magic-state supply models, including asynchronous and probabilistic state production, as well as architectures with memory for storing unused magic states across supply periods.
Future work could characterize the resulting tradeoff between surgery space and makespan, including when shorter measurements compensate for the added Clifford operations.

\section*{Code Availability}
\label{sec:code}

The compiler pipeline described in this work is implemented in Python and is available at \url{https://github.com/panand2257/ionq-qldpc-compiler}. The repository also includes Lean~4 proofs of the mathematical rules behind the main compiler steps: Clifford commutation, scheduling, tiers, depth budget, recombination and canonicalization.

\section*{Acknowledgements}
\label{sec:ack}
P.A. would like to thank IonQ colleagues for helpful discussions and feedback, as this work started as an IonQ summer internship project. On the MIT side, P.A. and D.R.E. acknowledge support from the MIT Fellowship. D.R.E. acknowledges Octo Autoformalization tool support from the company Axiomatic\_AI.
J.B., D.D., B.P., and P.A. conceived the project. P.A.
performed the simulations and theoretical work for the compiler pipeline. J.B., D.D., and B.P. contributed to the design and architecture of the compiler pipeline and the QLDPC surgery cost model. D.R.E. contributed to the Kahn algorithm, the cost model based scheduling idea, and Lean4 formalization.
P.A., D.D., and B.P. prepared the manuscript. All authors
discussed the results and revised the manuscript. D.D., B.P., and J.B.
supervised the project. The authors declare no competing interests.

\emph{Generative AI disclosure.} The authors used Claude (Anthropic), Gemini (Google), and ChatGPT (OpenAI) for assistance with manuscript drafting
and code development during preparation of this work. All scientific content,
results, figures, and conclusions were independently verified and remain the
sole responsibility of the authors.
\clearpage
\appendix
\section{Pauli-Product Identities and Generator Recombination}
\label{app:recombination}

\subsection{Two-Generator Commutation}
\label{app:two_gen}

For Paulis $P_1$ and $P_2$ on disjoint tensor factors, the two-block Clifford
gadget is
\begin{equation}
    C(P_{1},P_{2}) \equiv (P_{1}\otimes P_{2})_{\pi/4}(I\otimes P_{2})_{-\pi/4}(P_{1}\otimes I)_{-\pi/4},
    \label{eq:cgate}
\end{equation}
which for $P_1 = Z$, $P_2 = X$ is the CNOT of \Cref{eq:hs_ppr}. Applying
\Cref{eq:single_commute} to its three factors gives
(\Cref{fig:ppr_identity}(c.ii)):
\begin{equation}
    \begin{split}
        C(P_{1},P_{2})\cdot(P'\otimes I)_{\phi} &= (P'\otimes P_{2})_{\phi}\cdot C(P_{1},P_{2}),\\
        &\qquad \text{if } \{P_{1},P'\}=0,\\
        C(P_{1},P_{2})\cdot(I\otimes P')_{\phi} &= (P_{1}\otimes P')_{\phi}\cdot C(P_{1},P_{2}),\\
        &\qquad \text{if } \{P_{2},P'\}=0.
    \end{split}
    \label{eq:double_commute}
\end{equation}

\subsection{Clique Check Matrix}
\label{app:check_matrix}

Consider a clique on $n=2$ data qubits with generators $\{G_{i1}, G_{i2}\}$.
Suppose its corresponding PPRs are $\mathcal{T}_{i1}= X_1X_2$
and $\mathcal{T}_{i2}=Z_1Z_2$ (commuting: they anticommute on
both qubits, hence commute overall). Assigning ancilla $a_1$ to
$\mathcal{T}_{i1}$ and $a_2$ to $\mathcal{T}_{i2}$, gives $G_{i1}= X_1X_2Z_{a_1}$ and $G_{i2}= Z_1Z_2Z_{a_2}$.
Row $\ell$ of $H=[H_x\mid H_z]$ then encodes $\mathcal{T}_{i\ell}\otimes Z_{a_\ell}$ over the column
order (data qubits $1,2$, then ancillas $a_1,a_2$):
\begin{equation}
    \begin{gathered}
        H_x =
        \begin{array}{c|cccc}
             & d_1 & d_2 & a_1 & a_2 \\ \hline
            \mathrm{PPR}_1 & 1 & 1 & 0 & 0 \\
            \mathrm{PPR}_2 & 0 & 0 & 0 & 0
        \end{array}
        \;=\;
        \begin{pmatrix}1&1&0&0\\0&0&0&0\end{pmatrix}
        \\[0.8em]
        H_z =
        \begin{array}{c|cccc}
             & d_1 & d_2 & a_1 & a_2 \\ \hline
            \mathrm{PPR}_1 & 0 & 0 & 1 & 0 \\
            \mathrm{PPR}_2 & 1 & 1 & 0 & 1
        \end{array}
        \;=\;
        \begin{pmatrix}0&0&1&0\\1&1&0&1\end{pmatrix}
    \end{gathered}
\end{equation}
\Cref{sec:recomb} shows that row operations on $H$ give other
representations of the same clique.

\subsection{Generator Recombination Invariance}
\label{sec:recomb}

\begin{figure*}[t]
    \centering
    \includegraphics[width=0.55\textwidth]{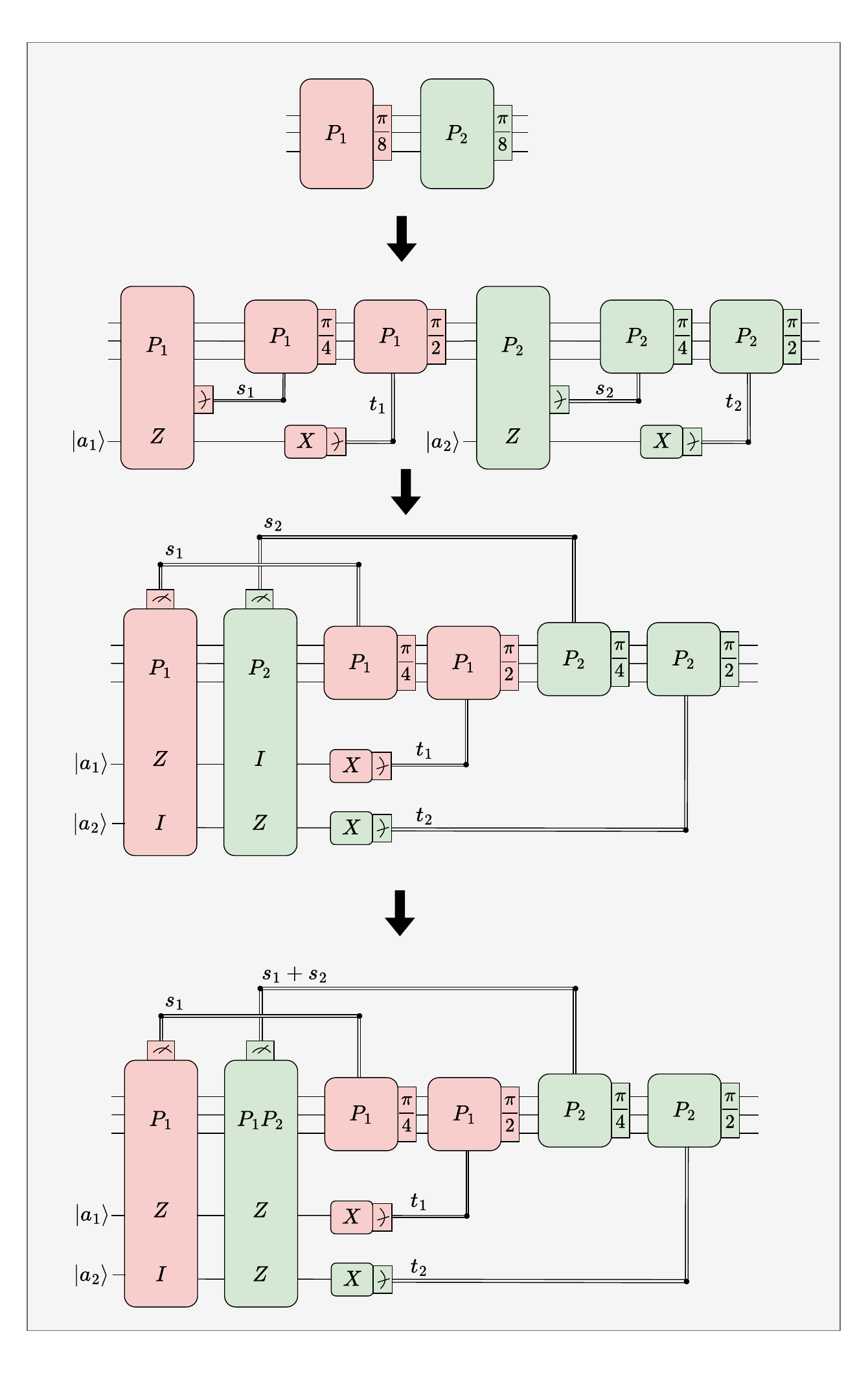}
    \caption{Generator recombination, worked example. Two independently
    scheduled T-like PPRs $P_1,P_2$ (top) are each expanded into the
    injection gadget of \Cref{def:gadget}: a joint PPM, an ancilla-disentangling
    measurement, and two classically controlled corrections keyed to the
    outcomes $s_i,t_i$ (second panel). Grouping the two joint measurements
    into one clique (third panel) exposes the freedom of \Cref{thm:recomb}:
    recombining the generators from $\{P_1\otimes Z_{a_1},\,P_2\otimes
    Z_{a_2}\}$ to $\{P_1\otimes Z_{a_1},\,P_1P_2\otimes Z_{a_1}Z_{a_2}\}$
    (\Cref{cor:rowops}, bottom panel) leaves the feedforward corrections on
    $P_1,P_2$ unchanged. Only the classical wiring changes: the second
    generator's outcome is now decoded as $s_1+s_2$.}
    \label{fig:clique_reduce}
\end{figure*}

\Cref{sec:ppm} represents a clique of $p$ mutually commuting T-like PPRs as
$p$ rows of a binary symplectic matrix $H$, and \Cref{sec:qldpc} row-reduces
$H$ in search of a cheaper surgery tier. Both steps rely on a fact stated
only informally so far: that injecting a clique's PPRs one generator at a
time is equivalent to measuring the clique jointly, and that recombining a
clique's generators by any invertible $\mathbb{F}_2$-linear map leaves the
physically realized joint measurement unchanged. This subsection makes both
claims precise.
Throughout, $\Pi_P^\mu := \tfrac{1}{2}\,(I+\mu P)$ with ($\mu\in\{+1,-1\}$, $P^2=I$).

\begin{definition}[T-like PPR injection gadget]
\label{def:gadget}
Injecting a T-like PPR $R_P(\pi/8)$ via one fresh ancilla $a$ prepared in
the magic state realizes
\begin{equation}
    |\psi'\rangle = C\,\Pi_{X_a}^{\xi}\,\Pi_{M}^{\mu}\,\big(|\psi\rangle\otimes|a\rangle\big),
    \qquad M := P\otimes Z_a,
    \label{eq:gadget}
\end{equation}
where $\mu$ is the outcome of $\PPM(M)$, $\xi$ is the outcome of a
subsequent $X_a$ measurement disentangling the ancilla, and
\begin{equation}
    C = \big(R_P(\tfrac\pi4)\big)^{s}\big(R_P(\tfrac\pi2)\big)^{t},
    \qquad s = \tfrac{1-\mu}2,\ \ t = \tfrac{1-\xi}2,
    \label{eq:correction}
\end{equation}
is the feedforward correction, where $(U)^{b}$ ($b\in\{0,1\}$) denotes $U$
applied conditionally on the classical bit $b$ ($U$ if $b=1$, identity if
$b=0$). This is the algebraic form of the circuit in \Cref{fig:ppr_identity}(d), and is the basis for the commutation and recombination results that follow.
\end{definition}

\begin{lemma}[Commutation across a clique]
\label{lem:commute}
Let $P_1,\ldots,P_k$ be pairwise commuting Paulis on $n$ data qubits
($[P_i,P_j]=0$ for all $i\ne j$), each injected via \Cref{def:gadget}
through its own fresh ancilla $a_i$, with $M_i := P_i\otimes Z_{a_i}$ and
correction $C_i$ built from $P_i$ and $a_i$ alone. Then for all $i\ne j$,
\begin{equation}
    [C_i,\Pi_{M_j}^{\mu_j}] = [C_i,\Pi_{X_{a_j}}^{\xi_j}]
    = [\Pi_{X_{a_i}}^{\xi_i},\Pi_{M_j}^{\mu_j}] = [\Pi_{M_i}^{\mu_i},\Pi_{M_j}^{\mu_j}] = 0,
    \label{eq:four_commutators}
\end{equation}
and sequentially injecting all $k$ generators in program order produces
\begin{equation}
    |\psi_k\rangle = \Big(\prod_{i=k}^{1} C_i\Big)
    \Big(\prod_{i=k}^{1}\Pi_{X_{a_i}}^{\xi_i}\Big)
    \Big(\prod_{i=k}^{1}\Pi_{M_i}^{\mu_i}\Big)\,|\psi_0\rangle,
    \label{eq:clique_factored}
\end{equation}
in which every factor within each of the three parenthesized blocks
commutes with every other factor in the same block.
\end{lemma}

\begin{proof}
Fix $i\ne j$. The ancillas $a_1,\ldots,a_k$ are distinct fresh qubits,
disjoint from the $n$ data qubits and from each other, so $Z_{a_i},X_{a_i}$
commute with $P_j,Z_{a_j},X_{a_j}$ as operators on disjoint tensor factors.
Together with the hypothesis $[P_i,P_j]=0$, this gives $[M_i,M_j]=0$ and
$[M_i,X_{a_j}]=0$. Since $C_i$ is a function of $P_i$ and operators on
qubit $a_i$ only, and $[P_i,P_j]=[P_i,Z_{a_j}]=[P_i,X_{a_j}]=0$, $C_i$
commutes with $M_j$ and with $X_{a_j}$, hence with
$\Pi_{M_j}^{\mu_j}=\tfrac{I+\mu_jM_j}2$ and
$\Pi_{X_{a_j}}^{\xi_j}=\tfrac{I+\xi_jX_{a_j}}2$. The remaining two
commutators of \Cref{eq:four_commutators} follow the same way from
$[X_{a_i},M_j]=0$ and $[M_i,M_j]=0$.

Given \Cref{eq:four_commutators}, \Cref{eq:clique_factored} follows from the
sequentially-composed gadget
\[
|\psi_k\rangle = C_k\Pi_{X_{a_k}}^{\xi_k}\Pi_{M_k}^{\mu_k}\cdots
C_1\Pi_{X_{a_1}}^{\xi_1}\Pi_{M_1}^{\mu_1}\,|\psi_0\rangle
\]
by repeatedly transposing adjacent commuting factors (a finite
bubble-sort), grouping the $k$ corrections, the $k$ disentangling
projectors, and the $k$ raw PPM projectors into three internally
order-independent blocks.
\end{proof}

\Cref{lem:commute} reduces the physics of a clique to the third block of
\Cref{eq:clique_factored}, the product of raw PPM projectors
$\prod_i\Pi_{M_i}^{\mu_i}$ - the joint measurement of \Cref{sec:ppm}. The
next result is the generator-recombination freedom \cite{sethi2026optimizing} used by the
row-reduction of \Cref{sec:qldpc}; \Cref{fig:clique_reduce} illustrates it for
two rotations.

\begin{theorem}[Generator Recombination Invariance]
\label{thm:recomb}
Let $M_1,\ldots,M_k$ be pairwise commuting Pauli operators
($M_i^2=I$, $[M_i,M_j]=0$ for all $i,j$), let $m=(m_1,\ldots,m_k)\in\mathbb{F}_2^k$
encode eigenvalues $\mu_i=(-1)^{m_i}$, and define the joint projector
\begin{equation}
    \Pi_M^m := \frac1{2^k}\prod_{i=1}^k\big(I+(-1)^{m_i}M_i\big).
    \label{eq:joint_projector}
\end{equation}
For any $A\in GL(k,\mathbb{F}_2) = \{X\in\mathbb{F}_2^{k\times k}:\operatorname{rank}(X)=k\}$,
define the recombined generators and outcomes
\begin{equation}
    M_i' := \prod_{j=1}^k M_j^{A_{ij}}, \qquad m' := Am \pmod 2.
    \label{eq:recombination}
\end{equation}
Then $\Pi_{M'}^{m'} = \Pi_M^m$.
\end{theorem}

\begin{proof}
Expanding \Cref{eq:joint_projector}: each factor $(I+(-1)^{m_i}M_i)$
contributes either $I$ or $(-1)^{m_i}M_i$ to a given term of the
fully-expanded product, one term for each of the $2^k$ subsets of
$\{1,\ldots,k\}$ selected to contribute their $M_i$ factor. Writing
$x\in\mathbb{F}_2^k$ for the indicator vector of this subset,
\begin{equation}
    \Pi_M^m = \frac1{2^k}\sum_{x\in\mathbb{F}_2^k}(-1)^{m^Tx}\prod_{j=1}^k M_j^{x_j}.
    \label{eq:fourier}
\end{equation}
Apply \Cref{eq:fourier} to $\Pi_{M'}^{m'}$ and substitute
\Cref{eq:recombination}, using $(m')^T = m^TA^T$:
\[
\Pi_{M'}^{m'} = \frac1{2^k}\sum_{x\in\mathbb{F}_2^k}(-1)^{m^TA^Tx}
\prod_{j=1}^k\Big(\prod_{\ell=1}^k M_\ell^{A_{j\ell}}\Big)^{x_j}.
\]
Since the $M_\ell$ pairwise commute, exponents add and the double product
regroups by $\ell$:
\[
\prod_{j=1}^k\prod_{\ell=1}^k M_\ell^{A_{j\ell}x_j}
= \prod_{\ell=1}^k M_\ell^{\sum_j A_{j\ell}x_j}
= \prod_{\ell=1}^k M_\ell^{(A^Tx)_\ell},
\]
so
\[
\Pi_{M'}^{m'} = \frac1{2^k}\sum_{x\in\mathbb{F}_2^k}(-1)^{m^T(A^Tx)}
\prod_{\ell=1}^k M_\ell^{(A^Tx)_\ell}.
\]
Because $A\in GL(k,\mathbb{F}_2)$, so is $A^T$
($\operatorname{rank}(A^T)=\operatorname{rank}(A)=k$), so $x\mapsto y:=A^Tx$
is a bijection of $\mathbb{F}_2^k$ onto itself
($\dim\operatorname{im}(A^T) = k \Rightarrow \operatorname{im}(A^T)=\mathbb{F}_2^k$).
Reindexing the sum by $y$ and applying \Cref{eq:fourier} once more,
\[
\Pi_{M'}^{m'} = \frac1{2^k}\sum_{y\in\mathbb{F}_2^k}(-1)^{m^Ty}
\prod_{\ell=1}^k M_\ell^{y_\ell} = \Pi_M^m. \qedhere
\]
\end{proof}

\begin{remark}
For $k=2$, taking $A = \left(\begin{smallmatrix}1&0\\1&1\end{smallmatrix}\right)$
gives $M_1'=M_1$, $M_2'=M_1M_2$ and $m'=(m_1,\,m_1{+}m_2)$, i.e.\
$\nu_1=\mu_1$, $\nu_2=\mu_1\mu_2$ - the explicit computation of the source
derivation, which further verifies $(M_1M_2)M_1 = M_1^2M_2 = M_2$ directly
before invoking the general argument above.
\end{remark}

\begin{remark}[Corrections are keyed to the original generators]
\Cref{thm:recomb} guarantees $\Pi_{M'}^{m'}=\Pi_M^m$, but the correction
$C_i$ of \Cref{def:gadget} is a function of the \emph{original} $P_i$, not
of $M_i'$. Recombining generators therefore changes only which physical
joint measurement is performed and how its classical outcomes $m'$ are
linearly decoded back into $m=A^{-1}m'$ (recovering $\mu_i=(-1)^{m_i}$ for
every original generator); the feedforward corrections
$C_1,\ldots,C_k$ attached to $P_1,\ldots,P_k$ are themselves unaffected by
the choice of $A$ - after recombination the classical wiring feeding each
$C_i$ changes, but the correction gates do not.
\end{remark}

\begin{corollary}[Row operations on the clique check matrix]
\label{cor:rowops}
Represent a clique's $k$ generators by the rows of
$H=[H_x\mid H_z]\in\mathbb{F}_2^{k\times2(n+k)}$ of \Cref{sec:ppm}, row $i$
encoding $M_i = P_i\otimes Z_{a_i} = X^{h_{x,i}}Z^{h_{z,i}}$ (phase
dropped). For any $A\in GL(k,\mathbb{F}_2)$,
\begin{equation}
    H_x' := AH_x, \qquad H_z' := AH_z
    \label{eq:row_transform}
\end{equation}
encodes the recombined generators $M_i'=\prod_jM_j^{A_{ij}}$ of
\Cref{thm:recomb} up to sign, $M_i' = (-1)^{b_i}Q_i$, where $Q_i$ is the
Hermitian Pauli encoded by row $i$ of $H'$ and $b\in\mathbb{F}_2^k$ is fixed by
$A$ and $H$. Measuring $Q_1,\ldots,Q_k$ therefore realizes
$\Pi_{M'}^{Am}=\Pi_M^m$ with outcome bits $Am\oplus b$: transforming $H$ by any
invertible $\mathbb{F}_2$-matrix leaves the physically realized joint
measurement unchanged, provided the classical outcome bits are transformed by
the same $A$ and corrected by $b$.
\end{corollary}
\begin{proof}
$M_i' = \prod_jM_j^{A_{ij}} = \prod_j\big(X^{h_{x,j}}Z^{h_{z,j}}\big)^{A_{ij}}
= X^{\sum_jA_{ij}h_{x,j}}Z^{\sum_jA_{ij}h_{z,j}}$ (phase dropped), i.e.\
row $i$ of $H_x'$ is $\sum_jA_{ij}h_{x,j}=(AH_x)_i$ and likewise for
$H_z'$. Since $M_i'$ is a product of commuting Hermitian Paulis, it is
Hermitian, so the dropped phase relative to $Q_i$ is a sign $(-1)^{b_i}$; for
example, $(X_1X_2)(Z_1Z_2) = -Y_1Y_2$. The projector identity is
\Cref{thm:recomb} applied to $M_1,\ldots,M_k$.
\end{proof}

\Cref{cor:rowops} is exactly the row-operation move of \Cref{sec:qldpc}:
the elementary transvection $A = I_k + E_{ji}$ ($j\ne i$; $E_{ji}$ the
matrix unit with a $1$ in row $j$, column $i$) replaces generator $M_j$ by
$M_jM_i$, all other generators fixed, at zero cost.

\paragraph{Example (the two primitive moves).} Write
$H_x=[D_x\mid 0_{k\times k}]$, $H_z=[D_z\mid I_k]$ to separate the $n$
data-qubit columns ($D_x,D_z\in\mathbb{F}_2^{k\times n}$) from the $k$
ancilla columns; then \Cref{eq:row_transform} acts as
$H_x'=[AD_x\mid 0]$, $H_z'=[AD_z\mid A]$ (using $A\cdot 0 = 0$, $A\cdot I_k = A$).
Take $P_1=X_1X_2$, $P_2=X_2$ ($n=k=2$), so $D_x=\left(\begin{smallmatrix}1&1\\0&1\end{smallmatrix}\right)$, $D_z=0$.

\emph{Case 1 (combine into a product).}
$A=\left(\begin{smallmatrix}1&1\\0&1\end{smallmatrix}\right)$ gives
$AD_x=I_2$, $AD_z=0$, so $P_1'=X_1$, $P_2'=X_2$, and
$M_1'=X_1\otimes Z_{a_1}Z_{a_2}=M_1M_2$, $M_2'=X_2\otimes Z_{a_2}=M_2$:
$\PPM_1\to\PPM_1\cdot\PPM_2$, $\PPM_2$ unchanged.

\emph{Case 2 (permute).}
$A=\left(\begin{smallmatrix}0&1\\1&0\end{smallmatrix}\right)$ gives
$AD_x=\left(\begin{smallmatrix}0&1\\1&1\end{smallmatrix}\right)$, $AD_z=0$,
so $P_1'=X_2$, $P_2'=X_1X_2$, and $M_1'=X_2\otimes Z_{a_2}=M_2$,
$M_2'=X_1X_2\otimes Z_{a_1}=M_1$: $\PPM_1\leftrightarrow\PPM_2$, a pure
relabeling.

Since every $A\in GL(k,\mathbb{F}_2)$ factors into elementary transvections
$I_k+E_{ji}$ and permutation matrices (Gaussian elimination over
$\mathbb{F}_2$ needs no row scaling, as $1$ is the only nonzero scalar),
composing these two primitive moves realizes an arbitrary invertible
recombination of a clique's $k$ generators, each individual move free of
EC-cycle cost by \Cref{cor:rowops}.

\clearpage
\section{Compiler Pipeline Details}
\label{app:pipeline}

\subsection{PPR Expansion}

Transpiled circuits use the gate set $\{X, Y, Z, H, S, S^\dagger,\allowbreak T, T^\dagger,\allowbreak \mathrm{CNOT}\}$
of the PPR expander, with $CY$, $CZ$, and SWAP gates re-expressed in it;
\Cref{tab:ppr_expand} lists the first-pass decomposition of every gate in this
set (\Cref{sec:first_pass}).

\begin{table}[H]
\centering
\scriptsize
\caption{First-pass PPR decompositions. Sequences are in chronological (program)
order; in operator notation the rightmost factor acts first. $q$: qubit; $c$/$t$:
control/target for CX. Stored angle $\theta$ is the Litinski convention of
\Cref{sec:ppr}. The \texttt{id} gate produces zero PPRs.}
\label{tab:ppr_expand}
\begin{tabular}{llc}
\toprule
Gate & PPR sequence (chronological, Litinski $\theta$) & Contribution \\
\midrule
\texttt{t}   & $R_{Z_q}(+\pi/8)$ & $+1\,N_T$ \\
\texttt{tdg} & $R_{Z_q}(-\pi/8)$ & $+1\,N_T$ \\
\texttt{s}   & $R_{Z_q}(+\pi/4)$ & $+1\,N_C$ \\
\texttt{sdg} & $R_{Z_q}(-\pi/4)$ & $+1\,N_C$ \\
\texttt{x}   & $R_{X_q}(+\pi/4),\ R_{X_q}(+\pi/4)$ & $+2\,N_C$ \\
\texttt{y}   & $R_{Y_q}(+\pi/4),\ R_{Y_q}(+\pi/4)$ & $+2\,N_C$ \\
\texttt{z}   & $R_{Z_q}(+\pi/4),\ R_{Z_q}(+\pi/4)$ & $+2\,N_C$ \\
\texttt{h}   & $R_{Z_q}(+\pi/4),\ R_{X_q}(+\pi/4),\ R_{Z_q}(+\pi/4)$ & $+3\,N_C$ \\
\texttt{cx}  & $R_{Z_c X_t}(+\pi/4),\ R_{X_t}(-\pi/4),\ R_{Z_c}(-\pi/4)$ & $+3\,N_C$ \\
\bottomrule
\end{tabular}
\end{table}

\subsection{Clifford Frame Update}

For any unitary $U$ and Pauli operator $P$,
\begin{equation}
    R_P(\theta)\, U = U\, R_{U^\dagger P U}(\theta),
    \label{eq:frame_commute}
\end{equation}
so a T-like PPR can be moved past a Clifford prefix by conjugating its axis.
Each Clifford PPR updates the frame, and each T-like PPR is emitted with its
axis conjugated by the current frame, with any sign absorbed into its angle.

\begin{proposition}[Streaming correctness]
\label{prop:streaming}
Let $Q_1,\ldots,Q_N$ be the input PPR sequence (each T-like or Clifford) and
$F_j$ the product of all Clifford $Q_i$ with $i\le j$ ($F_0=I$). Processing
the sequence once left to right - conjugating each T-like $R_P(\theta)$ by
$P\mapsto F_{j-1}^\dagger P F_{j-1}$ and absorbing each Clifford into the frame
- then concatenating the transformed T-likes followed by the original Cliffords
realizes exactly $Q_N\cdots Q_1$.
\end{proposition}
\begin{proof}
Induction on prefix length $k$ with invariant $U_k=F_k\cdot T_k$. Each Clifford
step updates $F$ and leaves $T$ unchanged; each T-like step applies
\Cref{eq:frame_commute} to emit $R_{F_k^\dagger P F_k}(\theta)$. Taking $k=N$
gives the claim.
\end{proof}

\Cref{alg:policy_a} implements this pass; the paragraphs below describe its
two primitives.

\begin{algorithm}[H]
\caption{Clifford frame update (streaming pass)}
\label{alg:policy_a}
\begin{algorithmic}[1]
\Require PPR sequence $Q_1,\ldots,Q_N$ in program order, $n$ qubits
\Ensure $T$ (transformed T-like PPRs) $\|$ $C$ (Clifford tail)
\State $\Phi \gets$ identity tableau on $2n$ generators \Comment{$F_0=I$}
\State $T \gets \varnothing$; $C \gets \varnothing$
\For{$j = 1,\ldots,N$}
    \If{$Q_j = R_P(\theta)$ is T-like}
        \State $(P',s) \gets \Call{ConjugatePauli}{\Phi, P}$ \Comment{$s\in\{0,2\}$; $O(n)$}
        \State $T \gets T \,\|\, R_{P'}((-1)^{s/2}\theta)$ \Comment{$s=2$ absorbs $-1$ phase into angle sign}
    \Else \Comment{Clifford}
        \State $\Phi \gets \Call{Absorb}{\Phi, Q, \theta}$ \Comment{$O(n^2)$ for $|\theta|=\pi/4$; $O(n)$ for $|\theta|=\pi/2$}
        \State $C \gets C \,\|\, Q_j$
    \EndIf
\EndFor
\State \Return $T \,\|\, C$
\end{algorithmic}
\end{algorithm}

\paragraph{Tableau representation \cite{aaronson2004improved}.}
The map $\Phi_j(\cdot):=F_j^\dagger(\cdot)F_j$ is maintained incrementally as
a binary-symplectic tableau. Since $\Phi_j$ is a linear automorphism of the
Pauli group, it suffices to store the images of the $2n$ generators
$\{X_1,\ldots,X_n,Z_1,\ldots,Z_n\}$: each image is a bit pair
$(\mathrm{tab}_x[i],\mathrm{tab}_z[i])\in\mathbb{F}_2^n\times\mathbb{F}_2^n$
and a phase exponent $\mathrm{ph}[i]\in\{0,1,2,3\}$, giving
$\Phi_j(g_i)=i^{\mathrm{ph}[i]}\cdot(\text{Pauli string of the bit pair})$.

\paragraph{Evaluating $\Phi_j(P)$.}
Conjugation distributes over tensor factors, and $Y_\ell=iX_\ell Z_\ell$ reduces
each qubit to two stored rows:
\begin{equation}
    \Phi_j(Y_\ell) = i\,\Phi_j(X_\ell)\,\Phi_j(Z_\ell).
    \label{eq:y_decomp}
\end{equation}
The running product accumulates qubit by qubit via XOR on bit pairs and Pauli
structure constants ($XY=iZ$, etc.) on phases, costing $O(n)$ total.

\paragraph{Absorbing a Clifford PPR.}
For $R_Q(\pm\pi/4)$ or $R_Q(\pi/2)$, only generators $g$ anticommuting with $Q$
need updating. Expanding $R_Q(\pi/4)=\frac{1}{\sqrt{2}}(I-iQ)$ with $\{Q,g\}=0$
gives the closed-form tableau update:
\begin{equation}
    \Phi_{j+1}(g) =
    \begin{cases}
        i\cdot \Phi_j(Q)\,\Phi_j(g) & \theta=+\pi/4,\\
        -i\cdot \Phi_j(Q)\,\Phi_j(g) & \theta=-\pi/4,\\
        -\,\Phi_j(g) & \theta=\pi/2.
    \end{cases}
    \label{eq:absorb_cases}
\end{equation}
The $\theta=\pi/2$ case flips only phases (no bit XOR), costing $O(n)$.
Quarter-turns require one $O(n)$ conjugate-Pauli call plus $O(n)$ row updates,
costing $O(n^2)$. Summed over the sequence,
\begin{equation}
    \text{Clifford frame update} = O(N_C\, n^2 + N_T\, n),
    \label{eq:policy_a_complexity}
\end{equation}
against $O(N_C\,N_T\,n)$ for pairwise Clifford-past-T-like commutation.

\begin{remark}
\label{rem:hermitian}
The conjugated Pauli $\Phi_{j-1}(P)$ for a T-like $P$ is always Hermitian
(phase $s\in\{0,2\}$, prefactor $\pm1$), since Clifford conjugation preserves
Hermiticity. The $-1$ case is absorbed into the angle via
$R_{-P'}(\theta)=R_{P'}(-\theta)$, so every emitted PPR carries a canonical
unsigned Pauli string.
\end{remark}

\subsection{Anticommutation DAG}

\Cref{alg:dag} builds the anticommutation DAG of \Cref{sec:dag} by pairwise
checks and computes the slot windows by a forward (ASAP) and a reverse (ALAP)
dynamic program.

\begin{algorithm}[H]
\caption{Anticommutation DAG and ASAP/ALAP window computation}
\label{alg:dag}
\begin{algorithmic}[1]
\Require T-like Pauli strings $P_1,\ldots,P_{N_T}$ in sequence order
\Ensure adjacency lists $\mathrm{preds}$, $\mathrm{succs}$; windows $\mathrm{asap}$, $\mathrm{alap}$; makespan $M_0$
\For{$j = 1,\ldots,N_T$} \Comment{build DAG; $O(N_T^2)$}
    \For{$i = 1,\ldots,j-1$}
        \If{$[P_i, P_j] \ne 0$}
            \State $\mathrm{preds}[j] \mathrel{+}= [i]$;\quad $\mathrm{succs}[i] \mathrel{+}= [j]$
        \EndIf
    \EndFor
\EndFor
\For{$j = 1,\ldots,N_T$} \Comment{forward DP: ASAP}
    \State $\mathrm{dp}[j] \gets 1 + \max\!\big(\{\mathrm{dp}[i] : i \in \mathrm{preds}[j]\} \cup \{0\}\big)$
\EndFor
\State $M_0 \gets \max_j \mathrm{dp}[j]$
\For{$j = N_T,\ldots,1$} \Comment{reverse DP: ALAP}
    \State $\mathrm{dp\_rev}[j] \gets 1 + \max\!\big(\{\mathrm{dp\_rev}[k] : k \in \mathrm{succs}[j]\} \cup \{0\}\big)$
\EndFor
\For{$j = 1,\ldots,N_T$}
    \State $\mathrm{asap}[j] \gets \mathrm{dp}[j] - 1$;\quad $\mathrm{alap}[j] \gets M_0 - \mathrm{dp\_rev}[j]$
\EndFor
\State \Return $\mathrm{preds}$, $\mathrm{succs}$, $\mathrm{asap}$, $\mathrm{alap}$, $M_0$
\end{algorithmic}
\end{algorithm}

\paragraph{Example.}
Consider four T-like PPRs on two qubits:
$P_1=XI,\ P_2=ZX,\ P_3=IX,\ P_4=IZ$
(logical qubit order: left character = qubit 0).
The six pairwise anticommutation checks yield three edges:
\begin{center}
\small
\begin{tabular}{ccl}
\toprule
Pair & Anticommute? & Edge \\
\midrule
$(P_1,P_2)$ & yes - $X$ vs $Z$ on qubit 0 & $1\to2$ \\
$(P_1,P_3)$ & no  - disjoint support       & - \\
$(P_1,P_4)$ & no  - disjoint support       & - \\
$(P_2,P_3)$ & no  - all factors commute    & - \\
$(P_2,P_4)$ & yes - $X$ vs $Z$ on qubit 1 & $2\to4$ \\
$(P_3,P_4)$ & yes - $X$ vs $Z$ on qubit 1 & $3\to4$ \\
\bottomrule
\end{tabular}
\end{center}
The DAG has edges $1\!\to\!2$, $2\!\to\!4$, $3\!\to\!4$; nodes 1 and 3 are
sources with no predecessors.

\emph{Forward DP:} $\mathrm{dp}=[1,2,1,3]$, giving $M_0=3$ and
$\mathrm{asap}=[0,1,0,2]$.

\emph{Reverse DP:} $\mathrm{dp\_rev}=[3,2,2,1]$, giving
$\mathrm{alap}=[0,1,1,2]$.

\begin{figure}[H]
    \centering
    \includegraphics[width=0.8\linewidth]{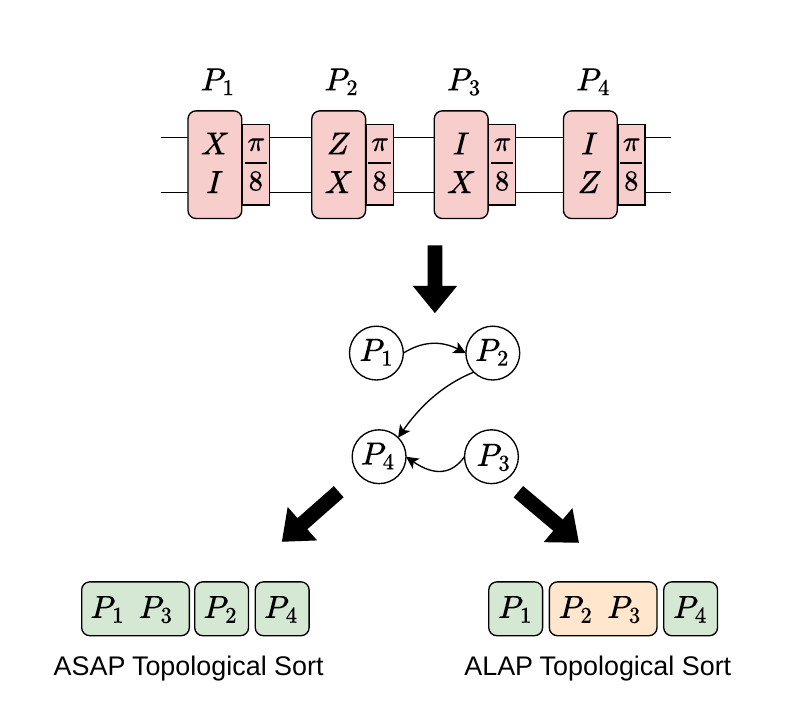}
    \caption{Worked example of the DAG construction and ASAP/ALAP windows.
    Four T-like PPRs $P_1=X_1$, $P_2=Z_1X_2$, $P_3=X_2$, $P_4=Z_2$ (all
    angle $\pi/8$) give the anticommutation DAG $P_1\to P_2\to P_4$,
    $P_3\to P_4$ ($P_1,P_3$ commute, so no edge between them; likewise
    $P_2,P_3$). The forward DP of \Cref{alg:dag} yields the ASAP
    grouping $\{P_1,P_3\}\mid\{P_2\}\mid\{P_4\}$, and its reverse DP
    yields the ALAP grouping
    $\{P_1\}\mid\{P_2,P_3\}\mid\{P_4\}$. Both achieve the same makespan
    $M_0=3$ and differ only in when $P_2$ vs.\ $P_3$ is scheduled. Slot
    boxes are colored by surgery tier (\Cref{def:clique_tier}): green for Tier~0
    (logically disjoint) and orange for Tier~1 (qubit-wise commuting
    overlap). The ASAP schedule keeps every slot at Tier~0, while the
    ALAP schedule pushes $\{P_2,P_3\}$ (overlapping on qubit~2, both $X$)
    to Tier~1.}
    \label{fig:dag}
\end{figure}

The resulting windows are:
\begin{center}
\small
\begin{tabular}{ccccc}
\toprule
Node & Pauli & $\mathrm{asap}$ & $\mathrm{alap}$ & Slack \\
\midrule
1 & $XI$ & 0 & 0 & 0 \\
2 & $ZX$ & 1 & 1 & 0 \\
3 & $IX$ & 0 & 1 & \textbf{1} \\
4 & $IZ$ & 2 & 2 & 0 \\
\bottomrule
\end{tabular}
\end{center}
Nodes 1, 2, 4 lie on the critical chain $1\!\to\!2\!\to\!4$ (length $M_0=3$)
and are fully constrained. Node 3, which feeds only into node 4, can be placed
in slot 0 or slot 1 without affecting the makespan - it has one slot of slack.
The Kahn scheduler exploits this freedom when choosing slot assignments.
\Cref{fig:dag} shows the two extreme groupings.

\subsection{Modified Kahn Scheduling}
\label{app:topo_sort}
\Cref{alg:kahn} is one pass of the modified Kahn sort of \Cref{sec:kahn} for a
fixed $\eta$.

\begin{algorithm}[H]
\caption{Modified Kahn's algorithm (single $\eta$ pass)}
\label{alg:kahn}
\begin{algorithmic}[1]
\Require window $(\mathrm{preds}, \mathrm{succs}, \mathrm{asap}, \mathrm{alap}, M_0, n)$; parameter $\eta\in[0,1]$
\Ensure slot assignment $\mathrm{slot}[1..n]$; $\mathrm{slot}[j]\in[\mathrm{asap}[j],\mathrm{alap}[j]]$
\State $\mathrm{in\_deg}[j] \gets |\mathrm{preds}[j]|$ for all $j$
\State $\mathrm{ready} \gets \{j : \mathrm{in\_deg}[j] = 0\}$
\For{$s = 0,\ldots,M_0-1$}
    \State $\mathrm{forced}   \gets \{j\in\mathrm{ready} : \mathrm{alap}[j]=s\}$
    \State $\mathrm{optional} \gets \{j\in\mathrm{ready} : \mathrm{alap}[j]>s\}$, sorted by $(\mathrm{alap}[j], j)$
    \State $n_{\mathrm{opt}} \gets \lfloor\eta\cdot|\mathrm{optional}|\rfloor$
    \State $\mathrm{assign} \gets \mathrm{forced} \cup \mathrm{optional}[{:}n_{\mathrm{opt}}]$
    \For{$j \in \mathrm{assign}$}
        \State $\mathrm{slot}[j] \gets s$
        \For{$k \in \mathrm{succs}[j]$}
            \State $\mathrm{in\_deg}[k] \mathrel{-}= 1$;\quad \textbf{if} $\mathrm{in\_deg}[k]=0$ \textbf{then} $\mathrm{ready} \mathrel{+}= [k]$
        \EndFor
    \EndFor
    \State $\mathrm{ready} \gets \mathrm{ready} \setminus \mathrm{assign}$
\EndFor
\State \Return $\mathrm{slot}$
\end{algorithmic}
\end{algorithm}

\paragraph{Example.}
Consider six T-like PPRs on four qubits with Pauli strings
$P_1{=}\mathtt{XIII}$, $P_2{=}\mathtt{IXII}$, $P_3{=}\mathtt{IIXI}$,
$P_4{=}\mathtt{IIIX}$, $P_5{=}\mathtt{ZIII}$, $P_6{=}\mathtt{XIXI}$.
The only anticommuting pairs (by qubit-wise parity) are
$\{P_1,P_5\}$ (X vs.\ Z on $q_0$) and $\{P_5,P_6\}$ (Z vs.\ X on $q_0$),
giving DAG edges $1{\to}5$ and $5{\to}6$.
The forward and reverse DPs yield $\mathrm{asap} = [0,0,0,0,1,2]$,
$\mathrm{alap} = [0,2,2,2,1,2]$, and $M_0=3$.
Nodes 1, 5, 6 are on the critical path; nodes 2, 3, 4 each have
$\mathrm{asap}=0$ and $\mathrm{alap}=2$, giving two slots of slack.

At $s{=}0$: forced $=\{1\}$, optional $=[2,3,4]$ (sorted by alap then index).
Because $|\mathrm{optional}|=3$, the count $n_\mathrm{opt}=\lfloor\eta\cdot3\rfloor$
jumps at $\eta=\tfrac{1}{3}$ and $\eta=\tfrac{2}{3}$.
Combined with the carry-over of unassigned nodes into $s{=}1$, running
$K{=}10$ evenly-spaced $\eta$ values produces \emph{five} distinct
schedules after deduplication:

\begin{center}
\footnotesize
\renewcommand{\arraystretch}{1.15}
\begin{tabular}{ccccl}
\toprule
$\eta$ & Slot 0 & Slot 1 & Slot 2 & Label \\
\midrule
$0$            & $\{1\}$         & $\{5\}$   & $\{2,3,4,6\}$ & A \\
$\tfrac{1}{3}$ & $\{1,2\}$       & $\{5\}$   & $\{3,4,6\}$   & B \\
$\tfrac{5}{9}$ & $\{1,2\}$       & $\{3,5\}$ & $\{4,6\}$     & C \\
$\tfrac{2}{3}$ & $\{1,2,3\}$     & $\{5\}$   & $\{4,6\}$     & D \\
$1$            & $\{1,2,3,4\}$   & $\{5\}$   & $\{6\}$       & E \\
\bottomrule
\end{tabular}
\end{center}

All five achieve $M_0{=}3$.  Schedule C ($\eta{=}5/9$) illustrates
inter-slot carry-over: $\eta$ is large enough to promote one node at $s{=}0$
but also large enough at $s{=}1$ to pull $P_3$ from the queue alongside the
forced $P_5$ (whose disjoint support $\mathtt{IIXI}$ vs.\ $\mathtt{ZIII}$
permits co-scheduling).  The five candidates are evaluated by the downstream
space-cost function, via the per-candidate sub-pipeline below.

\subsection{Efficient Scheduling}

\Cref{alg:sched} packs the simplified slots into supply-limited sub-batches
(\Cref{sec:kahn}). A slot with more than $F$ demands is split into
$\lceil |C_j|/F\rceil$ sub-batches; each starts at the current supply cycle,
and the supply pointer advances by $\lceil \alpha_\tau d/p\rceil$ periods.

\begin{algorithm}[H]
\caption{Efficient scheduling (tier-aware sub-batch assignment)}
\label{alg:sched}
\begin{algorithmic}[1]
\Require cliques $C_1,\ldots,C_M$ (slot order of the candidate); factory config $(F,p,d_{\rm code})$
\Ensure start/end EC-cycle for every demand; total makespan
\State $c \gets 0$ \Comment{running supply-cycle pointer}
\For{$j = 1,\ldots,M$}
    \For{$b = 0,\ldots,\lceil|C_j|/F\rceil - 1$}
        \State $\mathrm{batch} \gets C_j[\,bF\!:\!\min((b{+}1)F,|C_j|)\,]$
        \State build H matrix for $\mathrm{batch}$;\quad classify tier $\tau$ (\Cref{def:clique_tier})
        \State $\mathrm{dur} \gets \alpha_\tau\, d_{\rm code}$
        \State for each demand in $\mathrm{batch}$: start $\gets c\cdot p$;\; end $\gets c\cdot p + \mathrm{dur}$
        \State $c \gets c + \lceil \mathrm{dur} / p \rceil$
    \EndFor
\EndFor
\State \Return start/end cycles;\; makespan $\gets$ latest end cycle
\end{algorithmic}
\end{algorithm}

\subsection{Greedy Canonicalization}
\label{app:canon}

\Cref{alg:canon} lists the greedy canonicalization of \Cref{sec:qldpc} for
one seed. The search runs it without a depth limit, records a snapshot after
each of its operations, and keeps the lowest-cost snapshot that fits the budget
of its own tier. The 9 deterministic seeds of the search vary the
pivot-row rule, the pivot-qubit rule, row swaps, and the input row order
(\Cref{tab:seeds}); the 8 random seeds permute the rows of $H$ before the
pass.

\begin{algorithm}[H]
\caption{Greedy PPM clique canonicalization}
\label{alg:canon}
\begin{algorithmic}[1]
\Require commuting clique $H\in\mathbb{F}_2^{k\times 2(n+k)}$ ($n$ data $+$ $k$ ancilla qubits)
\Ensure $H$ reduced to $Z_{q_r}$ rows on distinct data pivots; row map $R$; Clifford pre-circuit \texttt{circuit}
\State $R \gets I_k$;\quad $\texttt{circuit} \gets []$;\quad $\mathrm{depth}[q] \gets 0\ \forall q$
\State $\mathrm{frozen} \gets \{n,\ldots,n{+}k{-}1\}$ \Comment{ancillas: no gates, no pivots}
\For{$r = 0,\ldots,k-1$}
    \State \textbf{Pivot row}: swap into position $r$ the row $i\ge r$ with fewest unfrozen support qubits \Comment{sparsity heuristic}
    \State \textbf{Pivot qubit} $q \gets \arg\min_{q'\in\mathrm{unfrozen\,supp}(H_r)}\mathrm{depth}[q']$ \Comment{balance depth}
    \If{entry of $H_r$ at $q$ is $X$}\; apply $H_q$ to $H$;\; append;\; $\mathrm{depth}[q]{+}{=}1$ \EndIf
    \If{entry of $H_r$ at $q$ is $Y$}\; apply $S_q,H_q$ to $H$;\; append both;\; $\mathrm{depth}[q]{+}{=}2$ \EndIf
    \Comment{pivot entry is now $Z_q$}
    \For{each unfrozen $p\in\mathrm{supp}(H_r),\ p\ne q$, sorted by $\mathrm{depth}[p]$ asc.} \Comment{greedy depth heuristic}
        \If{entry at $p$ is $X$}\; apply $H_p$;\; append;\; $\mathrm{depth}[p]{+}{=}1$ \EndIf
        \If{entry at $p$ is $Y$}\; apply $S_p,H_p$;\; append both;\; $\mathrm{depth}[p]{+}{=}2$ \EndIf
        \State apply $\mathrm{CNOT}(p{\to}q)$ to $H$;\; append
        \State $\mathrm{depth}[p],\mathrm{depth}[q]\gets\max(\mathrm{depth}[p],\mathrm{depth}[q])+1$
    \EndFor
    \For{each $j\ne r$ with $Z$ at $q$}
        \State $H_j\gets H_j\oplus H_r$;\quad $R_j\gets R_j\oplus R_r$ \Comment{free row op}
    \EndFor
    \State $\mathrm{frozen}\gets\mathrm{frozen}\cup\{q\}$
\EndFor
\State \Return $H,\,R,\,\texttt{circuit}$
\end{algorithmic}
\end{algorithm}

\begin{table}[H]
    \centering
    \scriptsize
    \setlength{\tabcolsep}{4pt}
    \caption{The $9$ deterministic canonicalization seeds. Row select
    ``first'' takes the first remaining row that still has unfrozen support.
    $^\dagger$Row selection is inert when swaps are disabled, because the pivot row of
    \Cref{alg:canon} is then the row at position $r$ in the input order;
    seeds 3 and 5 therefore behave identically.}
    \label{tab:seeds}
    \begin{tabular}{clccc}
        \toprule
        \# & Seed & Row select & Pivot select & Swaps \\
        \midrule
        1 & \texttt{det\_default} & min-weight & min-depth & yes \\
        2 & \texttt{det\_max\_weight\_row} & first & min-depth & yes \\
        3 & \texttt{det\_natural\_order} & min-weight$^\dagger$ & min-depth & no \\
        4 & \texttt{det\_reverse\_order} & min-weight$^\dagger$ & min-depth & no \\
        5 & \texttt{det\_max\_weight\_no\_swap} & first$^\dagger$ & min-depth & no \\
        6 & \texttt{det\_no\_depth\_pref} & min-weight & index & yes \\
        7 & \texttt{det\_max\_weight\_no\_depth} & first & index & yes \\
        8 & \texttt{det\_reverse\_max\_weight} & first$^\dagger$ & min-depth & no \\
        9 & \texttt{det\_no\_pref} & first$^\dagger$ & index & no \\
        \bottomrule
    \end{tabular}
    \\[3pt]
    \raggedright\scriptsize Input order: rows 1-3, 5-7, 9 use $H$ as given; rows 4, 8 use $H$ with rows reversed.
\end{table}

\clearpage
\onecolumngrid
\section{Additional Benchmark Results}
\label{app:results}

This appendix collects the results that \Cref{sec:eval} summarizes: the depth
and space reductions of every benchmark set, the factory sweeps of the two
circuits not shown there, and their routing maps.

\subsection{Depth Reduction}
\label{app:depth}

\begin{figure}[H]
    \centering
    \includegraphics[width=\textwidth]{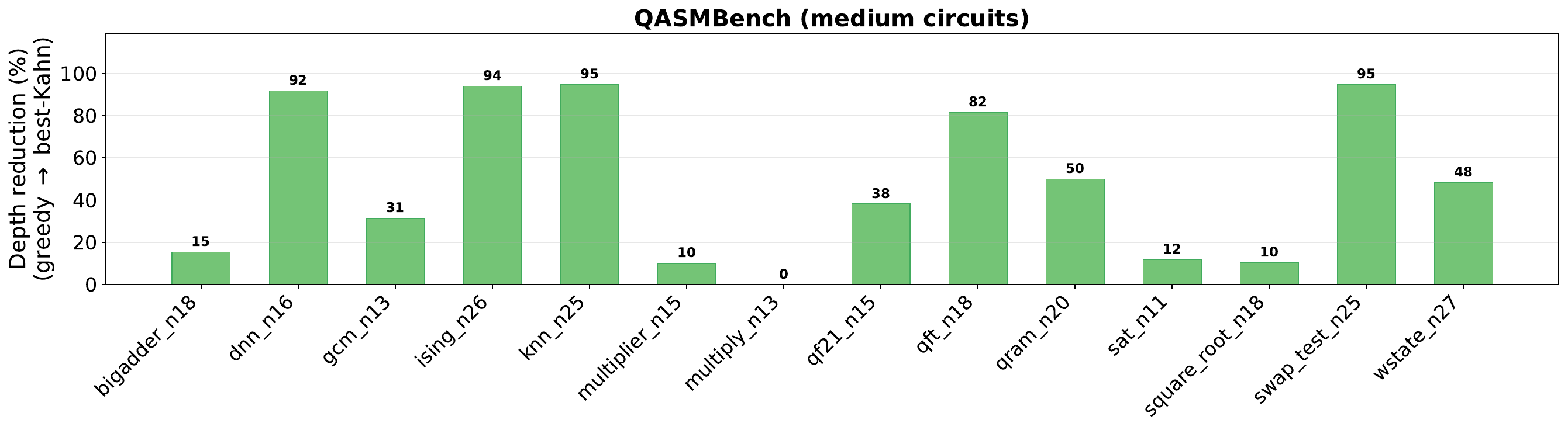}
    \caption{As \Cref{fig:small_tier}(a), for the 14 medium-tier circuits (11 to 27 qubits).}
    \label{fig:depth_reduction_medium}
\end{figure}

\begin{figure}[H]
    \centering
    \includegraphics[width=\textwidth]{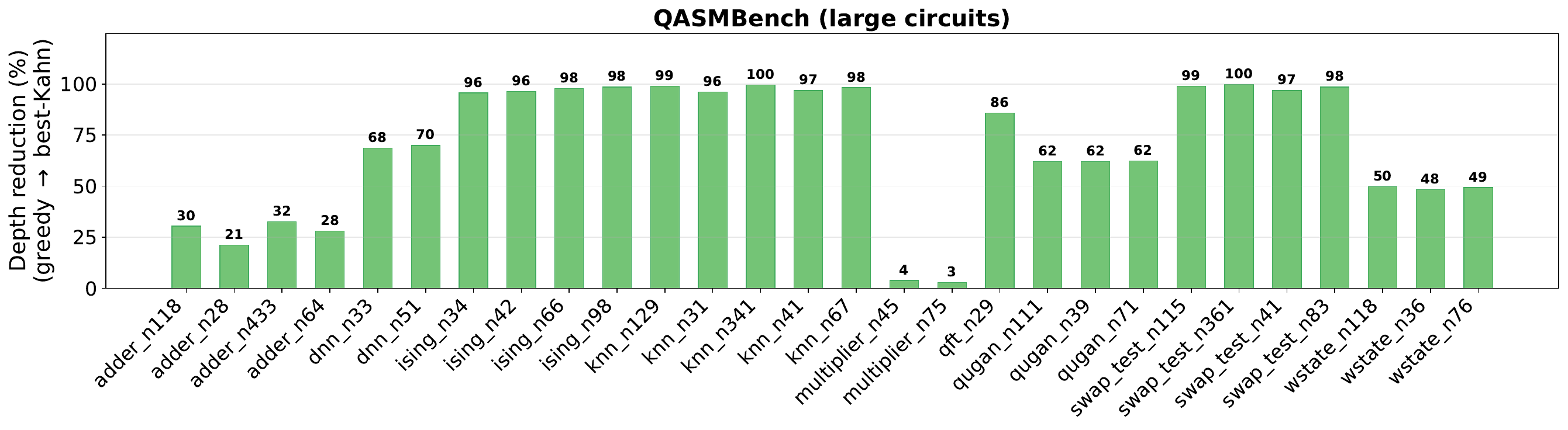}
    \caption{As \Cref{fig:small_tier}(a), with $K{=}5$ Kahn candidates, for 28
    large-tier circuits (28 to 433 qubits).}
    \label{fig:depth_reduction_large}
\end{figure}

\begin{figure}[H]
    \centering
    \includegraphics[width=\textwidth]{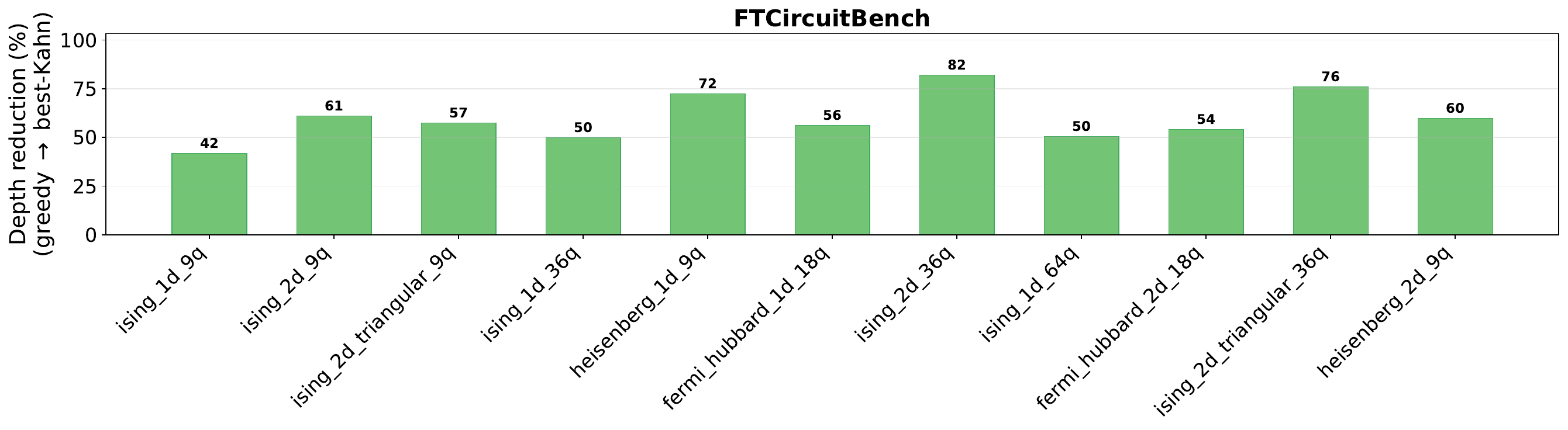}
    \caption{As \Cref{fig:small_tier}(a), with $K{=}5$ Kahn candidates, for the 11
    FTCircuitBench Hamiltonian-simulation circuits (9 to 64 qubits): Ising (1D, 2D, 2D
    triangular), Heisenberg (1D, 2D), and Fermi-Hubbard (1D, 2D) time evolution
    with five Trotter steps.}
    \label{fig:depth_reduction_ftcb}
\end{figure}

\Cref{fig:depth_reduction_medium,fig:depth_reduction_large,fig:depth_reduction_ftcb}
extend \Cref{fig:small_tier}(a) to the medium and large QASMBench tiers and to
FTCircuitBench.

\clearpage
\subsection{Space Reduction}
\label{app:space}

\begin{figure}[H]
    \centering
    \includegraphics[width=0.9\textwidth]{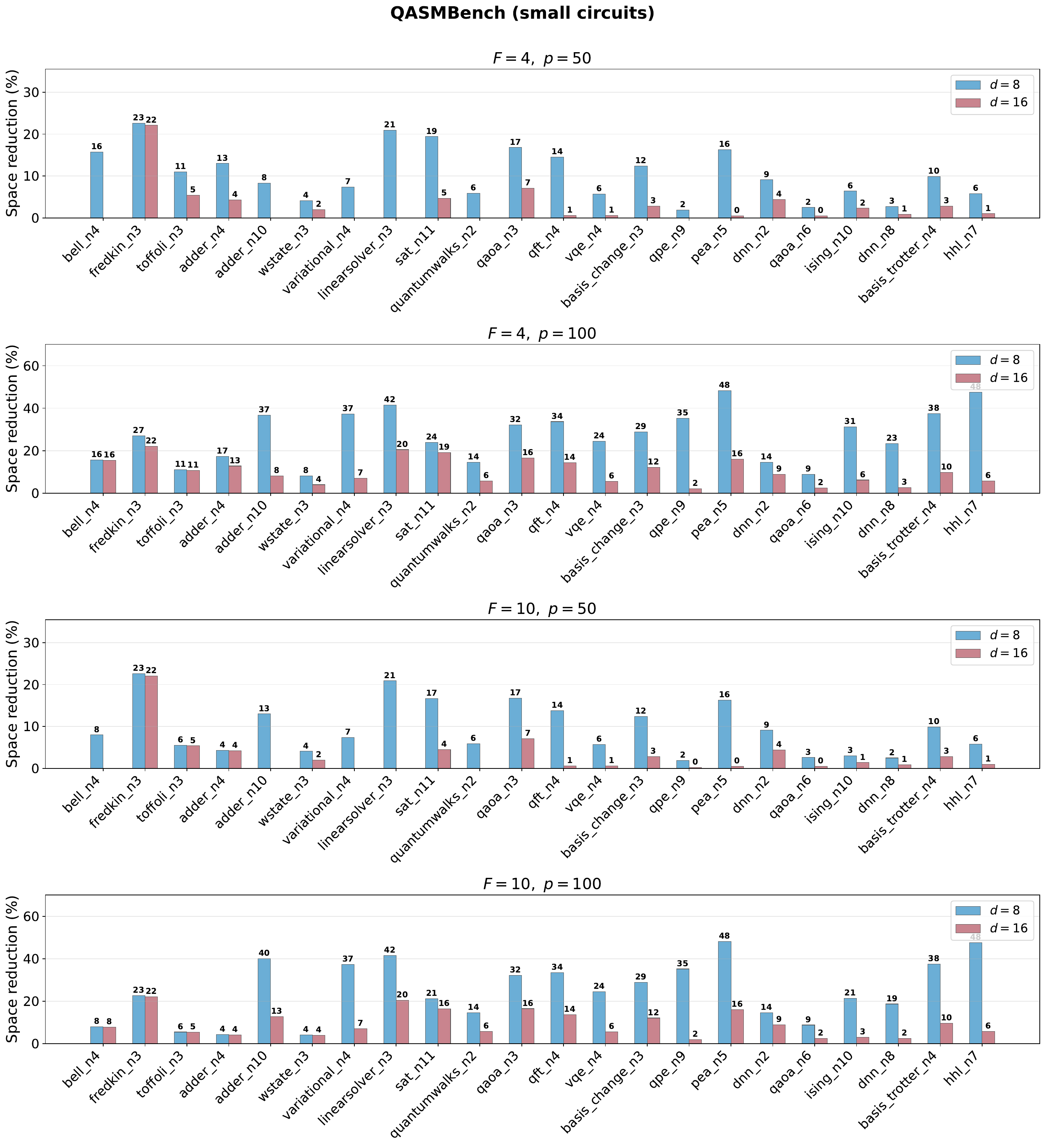}
    \caption{Space reduction for the 22 small-tier circuits at four factory regimes,
    $(F,p) \in \{4,10\} \times \{50,100\}$ EC cycles. Each bar shows
    $\Delta_{\rm space} = 1 - \mathrm{cost}_{\rm selected}/\mathrm{cost}_{\rm initial}$
    (\Cref{eq:space_reduction}), for code distance $d{=}8$ (blue) and $d{=}16$
    (rose). At each $(F,p,d)$, every one of the $K{=}10$ Kahn candidates is batched
    and canonicalized (best of $N_{\rm seeds}{=}17$ seeds), the candidate with the
    lowest total surgery space is kept, and the reduction is measured from its
    uncanonicalized cliques ($C{=}I$). The $F{=}10$, $p{=}100$ panel is the one
    shown in \Cref{fig:small_tier}(b).}
    \label{fig:space_reduction_small}
\end{figure}

\begin{figure}[H]
    \centering
    \includegraphics[width=\textwidth]{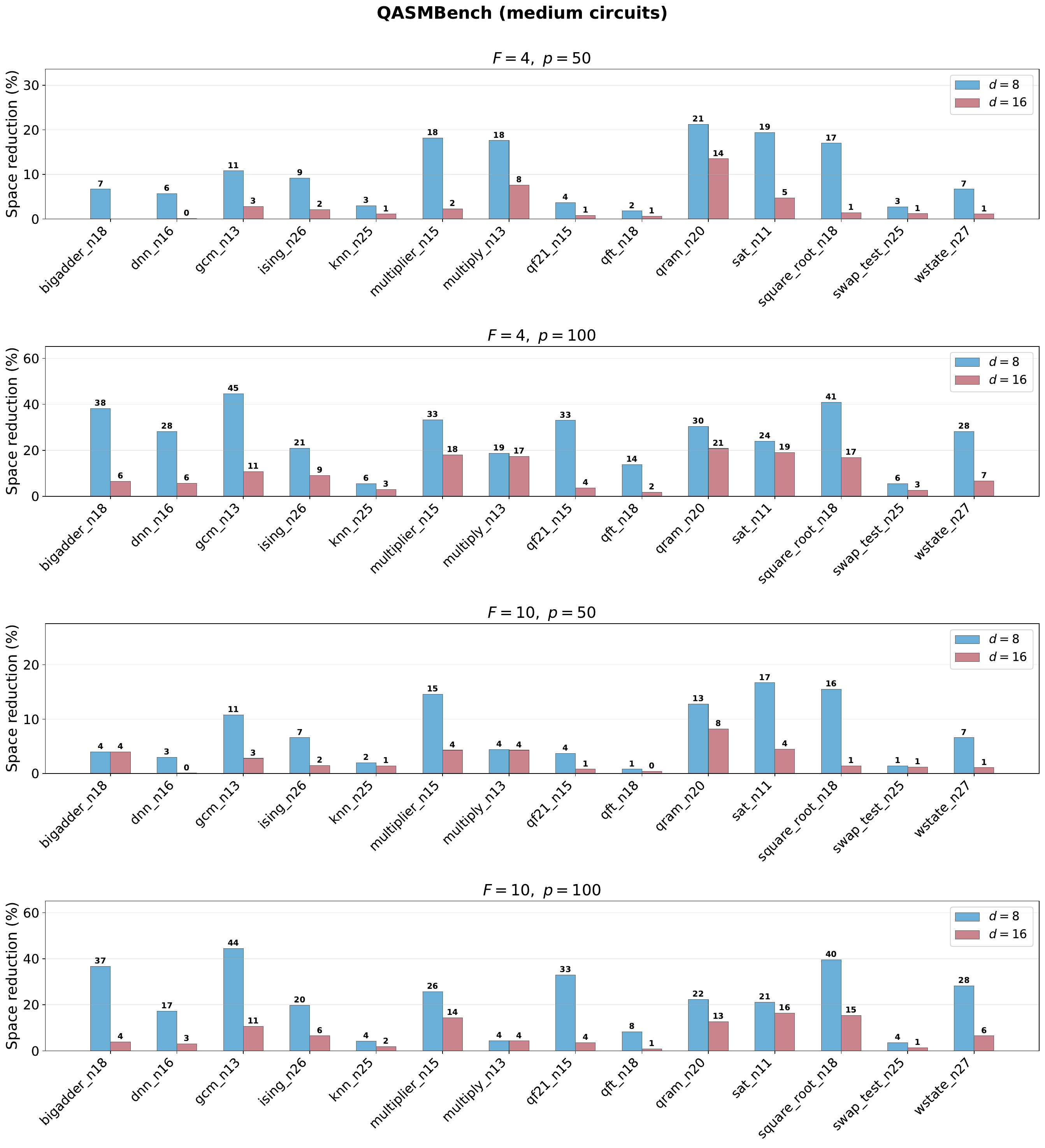}
    \caption{As \Cref{fig:space_reduction_small}, for the 14 medium-tier circuits (11 to 27 qubits).}
    \label{fig:space_reduction_medium}
\end{figure}

\begin{figure}[H]
    \centering
    \includegraphics[width=\textwidth]{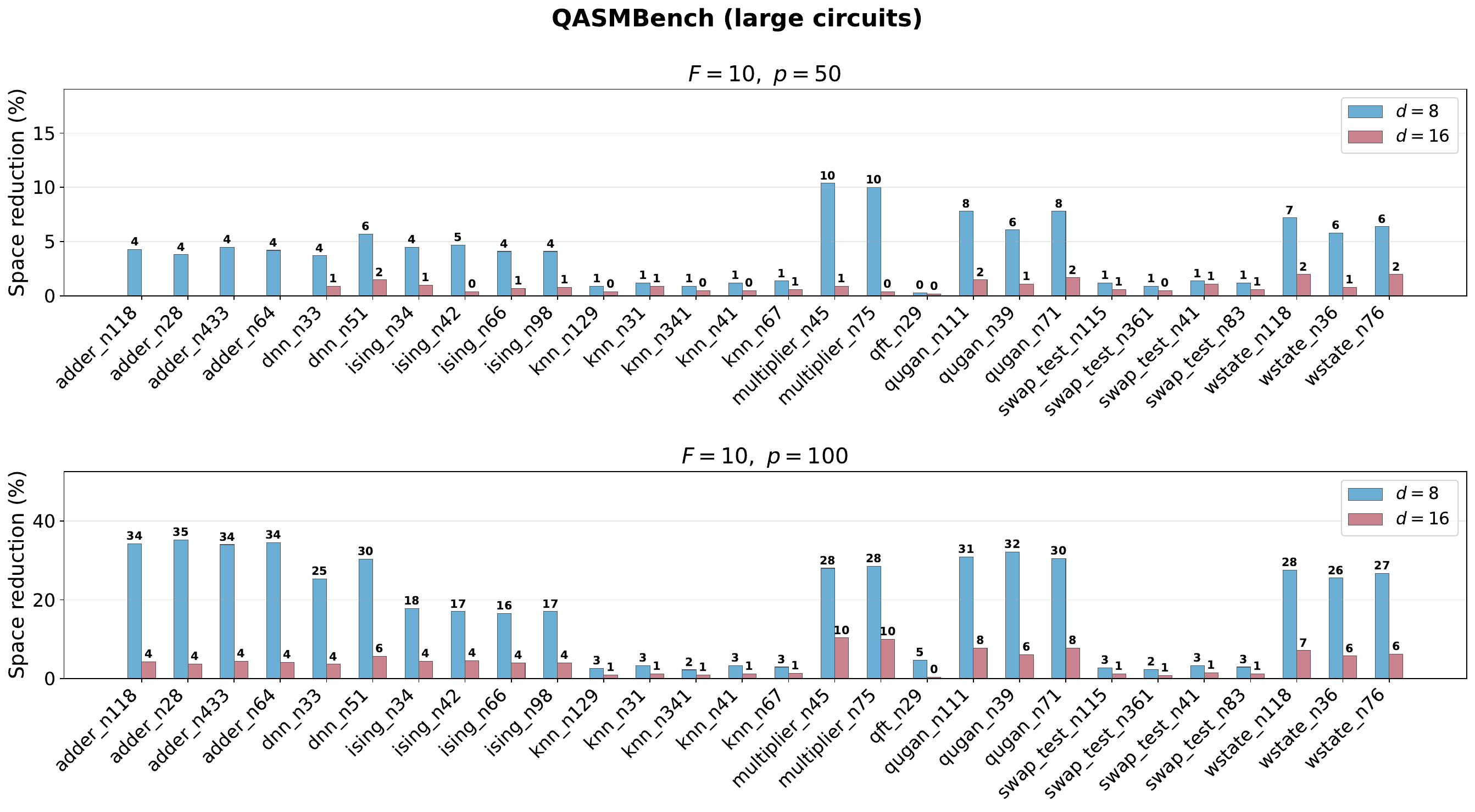}
    \caption{As \Cref{fig:space_reduction_small}, for 28 large-tier circuits (28 to 433
    qubits), at $F{=}10$ and
    $p \in \{50,100\}$ EC cycles only, with $K{=}5$ Kahn candidates.}
    \label{fig:space_reduction_large}
\end{figure}

\begin{figure}[H]
    \centering
    \includegraphics[width=\textwidth]{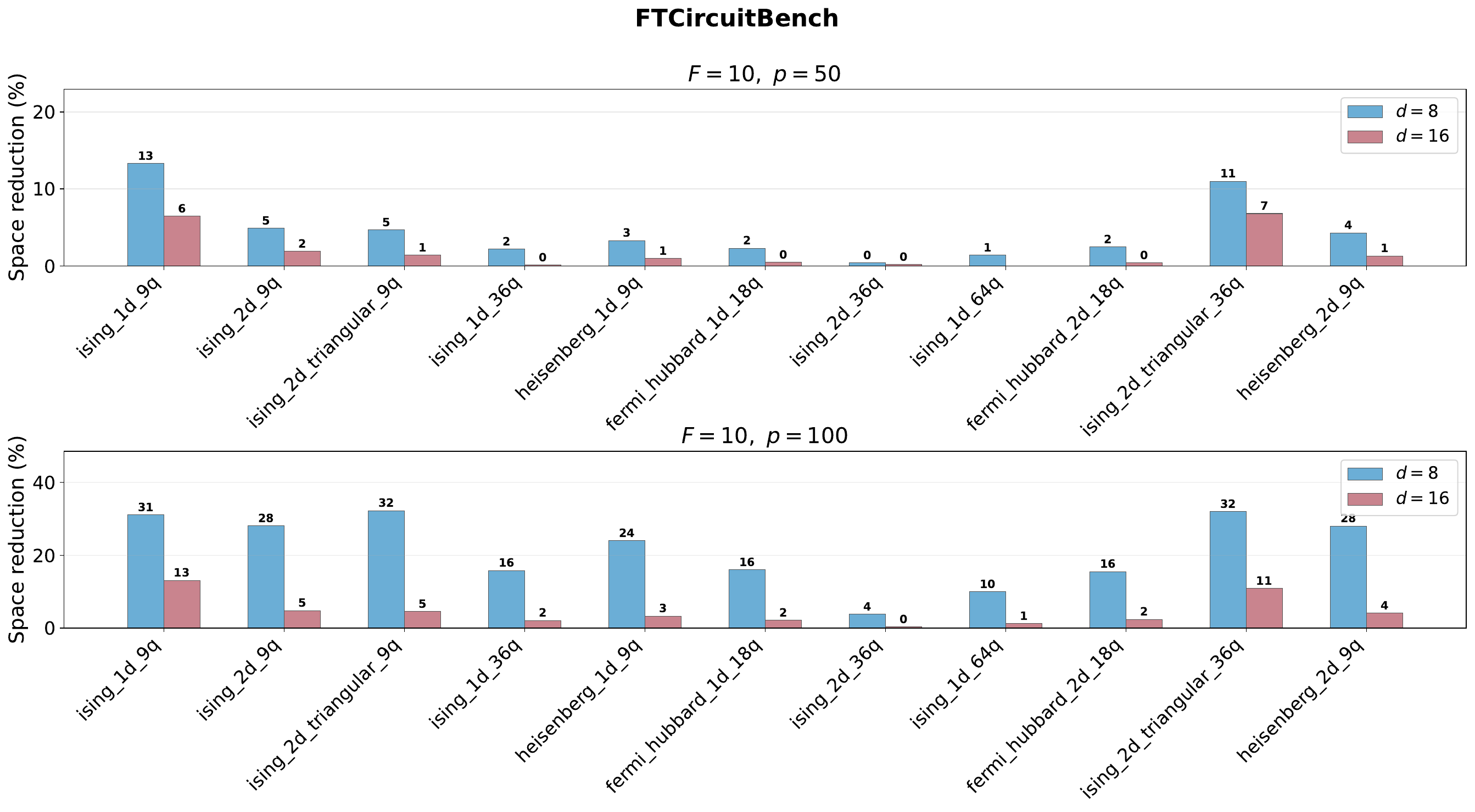}
    \caption{As \Cref{fig:space_reduction_small}, for the 11 FTCircuitBench circuits of
    \Cref{fig:depth_reduction_ftcb}, at $F{=}10$ and $p \in \{50,100\}$ EC
    cycles only, with $K{=}5$ Kahn candidates.}
    \label{fig:space_reduction_ftcb}
\end{figure}

\Cref{fig:space_reduction_small,fig:space_reduction_medium,fig:space_reduction_large,fig:space_reduction_ftcb}
give the space reduction of every circuit at all factory regimes of
\Cref{sec:benchmarks}: four for the small and medium tiers, and two for the
large tier and FTCircuitBench.

\subsection{Factory Sweeps}
\label{app:sweeps}

\begin{figure}[H]
    \centering
    \includegraphics[width=\textwidth]{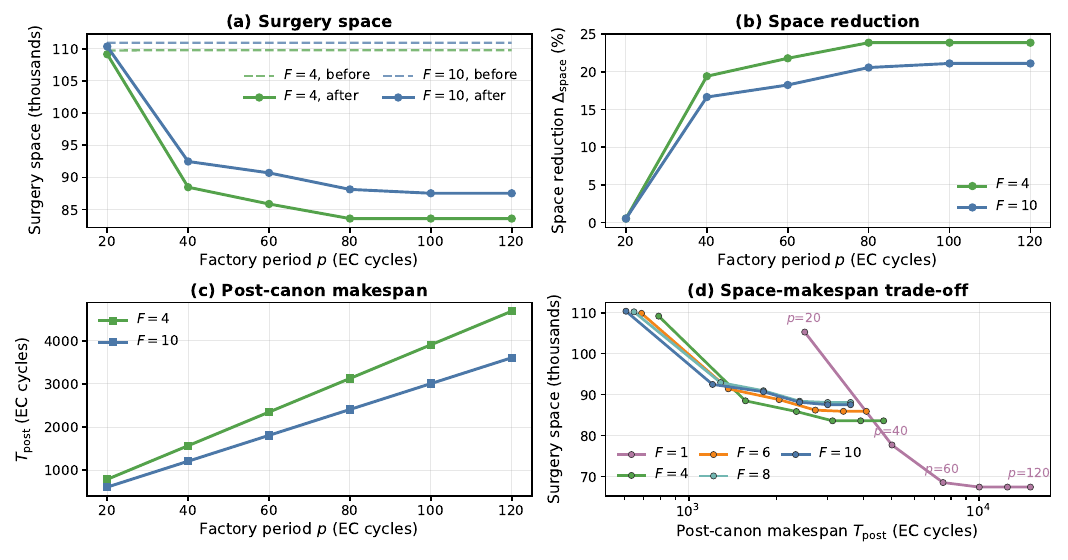}
    \caption{As \Cref{fig:sweep1d}, for \texttt{sat\_n11} (small tier).}
    \label{fig:sweep_app_sat}
\end{figure}

\begin{figure}[H]
    \centering
    \includegraphics[width=\textwidth]{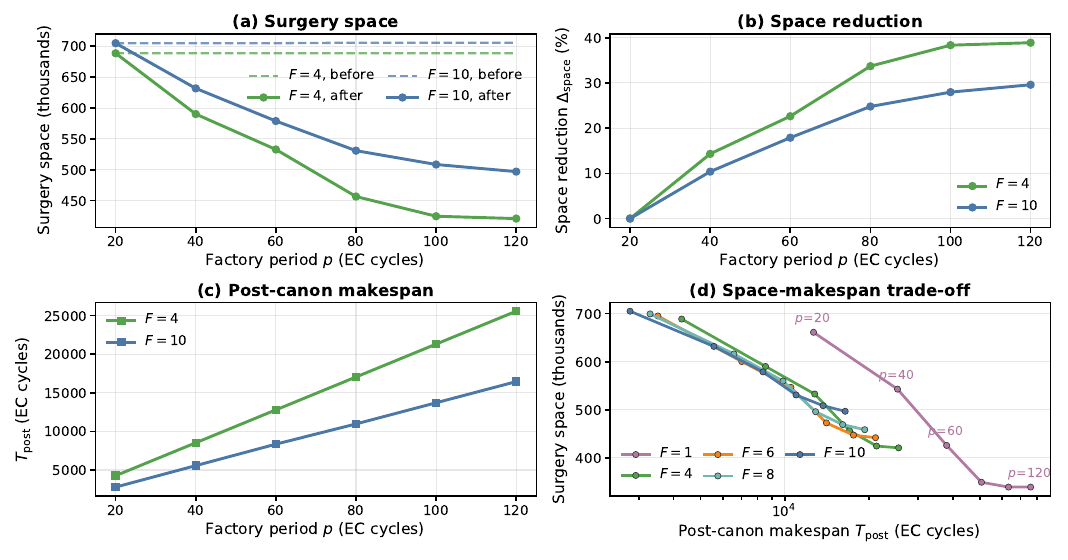}
    \caption{As \Cref{fig:sweep1d}, for \texttt{multiplier\_n45} (large tier),
    with selection over $K{=}5$ Kahn candidates.}
    \label{fig:sweep_app_mult}
\end{figure}

\begin{figure}[H]
    \centering
    \includegraphics[width=\textwidth]{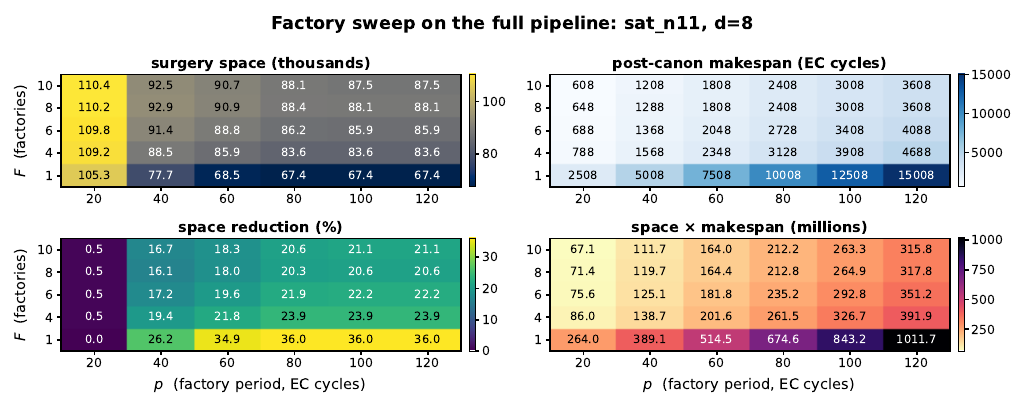}\\
    {\small (a)~\texttt{sat\_n11} (small)}
    \par\vspace{4pt}
    \includegraphics[width=\textwidth]{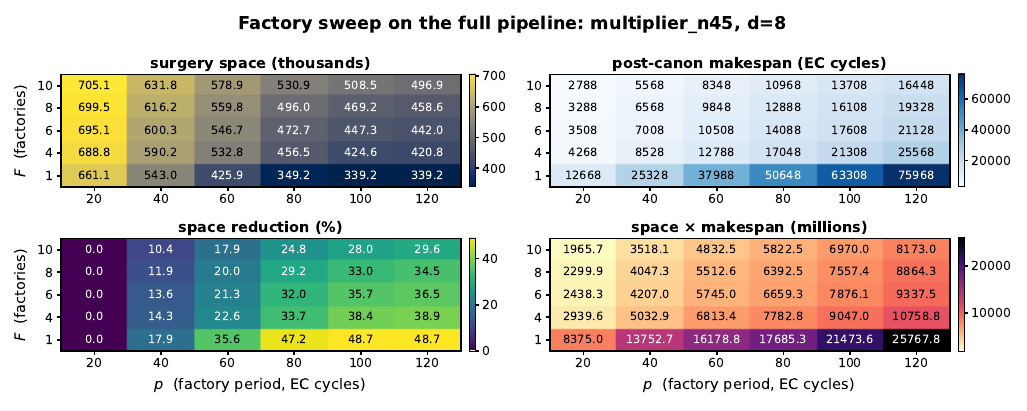}\\
    {\small (b)~\texttt{multiplier\_n45} (large)}
    \caption{As \Cref{fig:heatmap2d}, for (a) \texttt{sat\_n11} and
    (b) \texttt{multiplier\_n45} (selection over $K{=}5$ Kahn candidates).}
    \label{fig:heatmap2d_app}
\end{figure}

\Cref{fig:sweep_app_sat,fig:sweep_app_mult} repeat \Cref{fig:sweep1d}, and
\Cref{fig:heatmap2d_app} repeats \Cref{fig:heatmap2d}, for \texttt{sat\_n11}
and \texttt{multiplier\_n45}.

\clearpage
\subsection{Routing-Aware Canonicalization}
\label{app:routing}

\begin{figure}[H]
    \centering
    \includegraphics[width=\textwidth]{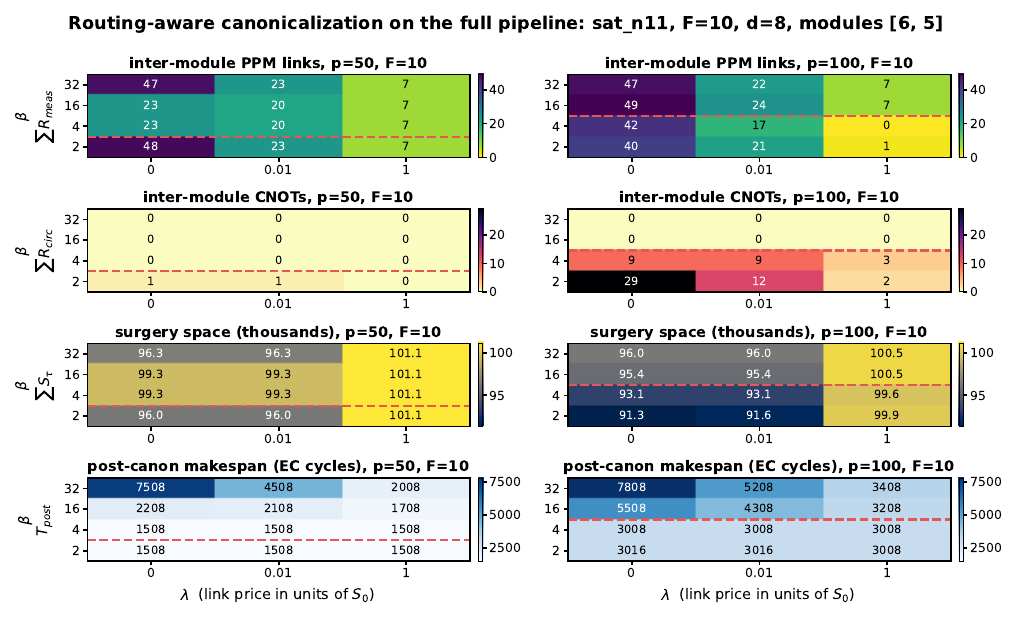}
    \caption{As \Cref{fig:routing_medium}, for \texttt{sat\_n11} (small tier), at
    $p{=}50$ (left) and $p{=}100$ (right); rows of panels show $\sum R_{\rm meas}$,
    $\sum R_{\rm circ}$, $\sum S_\tau$ (thousands), and $T_{\rm post}$.
    Increasing $\lambda$ removes inter-module links at a modest space cost and
    saturates quickly; the makespan benefits most at large $\beta$.}
    \label{fig:routing_small}
\end{figure}

\begin{figure}[H]
    \centering
    \includegraphics[width=\textwidth]{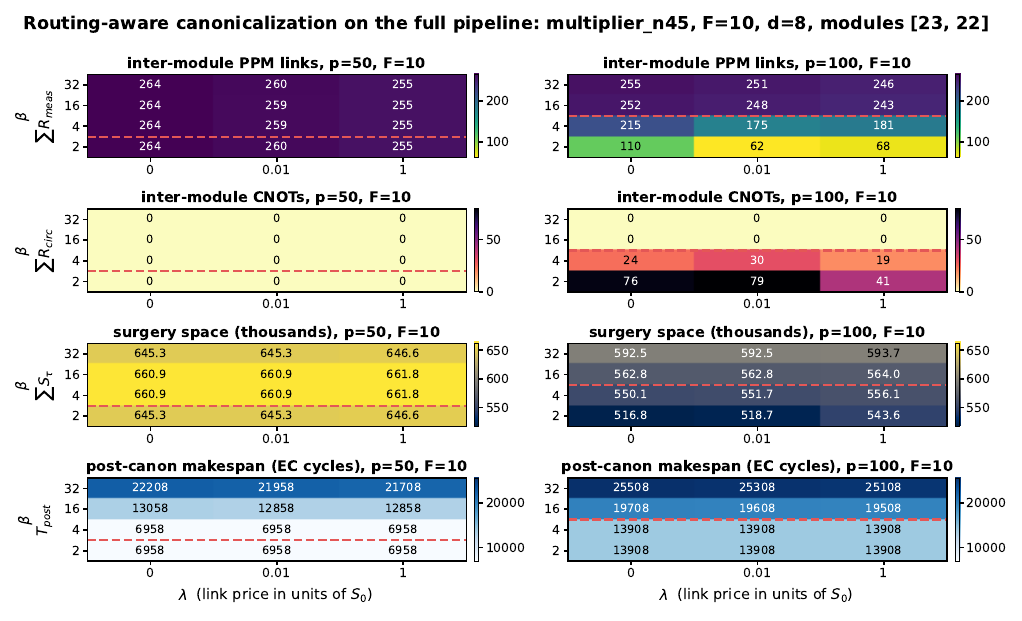}
    \caption{Routing-aware compiler heatmap for \texttt{multiplier\_n45} (large
    tier).}
    \label{fig:routing_large}
\end{figure}

\Cref{fig:routing_small,fig:routing_large} repeat the $(\beta,\lambda)$ maps of
\Cref{fig:routing_medium} for \texttt{sat\_n11} and \texttt{multiplier\_n45}, at
factory periods $p{=}50$ (left) and $p{=}100$ (right).

\clearpage
\section{Benchmark Circuit Corpus}
\label{app:qasmbench_table}

\Cref{tab:qasmbench_circuits} lists every circuit in the benchmark corpus
of \Cref{sec:qasmb}, by tier, together with its qubit count,
post-transpilation T-count, total gate count, and pipeline results.
$\Delta_{\rm depth}$ is the depth reduction relative to the greedy baseline
(\Cref{eq:depth_reduction}); $\Delta_{\rm space}$ is the space reduction at
$(F,p)=(10,100)$, $d=8$ (\Cref{eq:space_reduction}).
Results are shown for 74 unique circuits: 22 small, 14 medium, and 28 large
QASMBench circuits, plus 11 FTCircuitBench Hamiltonian-simulation circuits.

\begingroup
\footnotesize
\setlength{\LTcapwidth}{\textwidth}
\begin{longtable}{@{}lrrrrrrr@{}}
\caption{Benchmark circuits used in this work, by tier, with qubit count,
post-transpilation T-count / total gate count, and pipeline results at
$(F,p)=(10,100)$, $d=8$, with the Kahn schedule selected at that point among
$K{=}10$ (small, medium) or $K{=}5$ (large, FTCircuitBench) candidates.  T-count is the raw T-like PPR count before
within-cycle simplification.  QASMBench circuits are transpiled with the
gridsynth backend; FTCircuitBench entries are five-Trotter-step Hamiltonian
evolutions.  $\Delta S$ and $\Delta T$ are the routing-aware results of
\Cref{sec:routing_results} on a two-module machine with $\beta{=}16$ ($F{=}10$,
$p{=}100$, $d{=}8$, single ASAP schedule): $\Delta S$ and $\Delta T$ quantify the relative changes in surgery space and makespan at $(\beta,\lambda)=(16,10)$, with respect to the unmodified pipeline $(1,0)$ and routing-blind selection $(16,0)$, respectively.
}
\label{tab:qasmbench_circuits}\\
\toprule
Circuit & Qubits & T-count & Total ops & $\Delta_{\rm depth}$ (\%) & $\Delta_{\rm space}$ (\%) & $\Delta S$ (\%) & $\Delta T$ (\%) \\
\midrule
\endfirsthead
\multicolumn{8}{c}{\tablename\ \thetable{} (continued)} \\
\toprule
Circuit & Qubits & T-count & Total ops & $\Delta_{\rm depth}$ (\%) & $\Delta_{\rm space}$ (\%) & $\Delta S$ (\%) & $\Delta T$ (\%) \\
\midrule
\endhead
\midrule
\multicolumn{8}{r}{\textit{continued on next page}} \\
\endfoot
\bottomrule
\endlastfoot
\multicolumn{8}{l}{\textbf{Small tier}} \\
adder\_n10        &  10 &     48 &     138 &  0.0 & 40.0 &    23.3 &     0.0 \\
adder\_n4         &   4 &      8 &      23 &  0.0 &  4.3 &     4.5 & $-$93.8 \\
basis\_change\_n3 &   3 &    570 &    1652 & 50.5 & 28.8 &    24.8 &  $-$5.5 \\
basis\_trotter\_n4 &   4 &  12644 &   35681 & 57.7 & 37.5 &    41.8 &  $-$1.0 \\
bell\_n4          &   4 &      5 &      37 &  0.0 &  8.0 &     8.7 & $-$93.8 \\
dnn\_n2           &   2 &   1820 &    5135 & 35.6 & 14.5 &    17.0 &  $-$6.6 \\
dnn\_n8           &   8 &  10816 &   29944 & 83.5 & 18.7 &    16.9 &  $-$3.9 \\
fredkin\_n3       &   3 &      7 &      19 &  0.0 & 22.6 &    29.2 &     0.0 \\
hhl\_n7           &   7 &  14627 &   38339 & 22.3 & 47.6 &    40.6 &  $-$0.3 \\
ising\_n10        &  10 &   6478 &   17323 & 86.1 & 21.3 &     4.8 &  $-$2.3 \\
linearsolver\_n3  &   3 &     28 &     100 &  0.0 & 41.5 &    35.2 &     0.0 \\
pea\_n5           &   5 &   1227 &    3251 &  5.6 & 48.2 &    57.8 &     0.0 \\
qaoa\_n3          &   3 &    118 &     359 & 32.5 & 32.1 &    34.5 &  $-$4.1 \\
qaoa\_n6          &   6 &   2082 &    6097 & 66.8 &  8.8 &     3.7 &  $-$0.3 \\
qft\_n4           &   4 &    177 &     483 & 24.2 & 33.5 &    43.0 &  $-$1.4 \\
qpe\_n9           &   9 &    790 &    2138 & 40.1 & 35.2 &    28.8 &  $-$1.4 \\
quantumwalks\_n2  &   2 &    250 &     716 & 29.0 & 14.5 &    16.7 &  $-$7.9 \\
sat\_n11          &  11 &    256 &     615 & 11.8 & 21.1 &    12.9 & $-$41.8 \\
toffoli\_n3       &   3 &      7 &      18 &  0.0 &  5.5 &     0.0 & $-$93.8 \\
variational\_n4   &   4 &     88 &     270 & 49.4 & 37.3 &    54.9 &     0.0 \\
vqe\_n4           &   4 &    852 &    2307 & 73.7 & 24.4 &    23.7 &  $-$3.8 \\
wstate\_n3        &   3 &     23 &      85 &  0.0 &  4.1 &     2.1 & $-$12.7 \\
\addlinespace
\multicolumn{8}{l}{\textbf{Medium tier}} \\
bigadder\_n18     &  18 &     96 &     274 & 15.4 & 36.7 &    25.5 &     0.0 \\
dnn\_n16          &  16 &  22816 &   62720 & 91.8 & 17.3 &     4.1 &  $-$1.3 \\
gcm\_n13          &  13 &  11866 &   32246 & 31.4 & 44.5 &     5.1 &     0.0 \\
ising\_n26        &  26 &   2306 &    6239 & 94.0 & 19.7 &     3.8 &     0.0 \\
knn\_n25          &  25 &    686 &    1949 & 94.8 &  4.2 &     3.6 &     0.0 \\
multiplier\_n15   &  15 &    204 &     476 & 10.0 & 25.6 &     9.0 & $-$21.0 \\
multiply\_n13     &  13 &     36 &      95 &  0.0 &  4.4 &     5.8 & $-$39.4 \\
qf21\_n15         &  15 &   3718 &    9635 & 38.2 & 33.0 &    17.9 &  $-$0.2 \\
qft\_n18          &  18 &  13983 &   35884 & 81.6 &  8.3 &  $-$1.2 &  $-$0.1 \\
qram\_n20         &  20 &    128 &     296 & 50.0 & 22.3 &     8.5 & $-$21.8 \\
sat\_n11          &  11 &    256 &     615 & 11.8 & 21.1 &    12.9 & $-$41.8 \\
square\_root\_n18 &  18 &    780 &    2031 & 10.3 & 39.6 &    35.6 & $-$13.1 \\
swap\_test\_n25   &  25 &    700 &    2030 & 94.9 &  3.6 &     3.2 &  $-$0.9 \\
wstate\_n27       &  27 &   1442 &    4060 & 48.2 & 28.2 &     7.0 &     0.0 \\
\addlinespace
\multicolumn{8}{l}{\textbf{Large tier}} \\
adder\_n118       & 118 &    624 &   1782 & 30.4 & 34.2 &    29.8 &     0.0 \\
adder\_n28        &  28 &    144 &    412 & 21.1 & 35.2 &    27.3 &     0.0 \\
adder\_n433       & 433 &   2304 &   6577 & 32.5 & 34.0 &    30.0 &     0.0 \\
adder\_n64        &  64 &    336 &    960 & 27.9 & 34.5 &    29.9 &     0.0 \\
dnn\_n33          &  33 &   6002 &  16250 & 68.5 & 25.3 &     0.7 &     0.0 \\
dnn\_n51          &  51 &  10041 &  27121 & 69.9 & 30.3 &     0.4 &     0.0 \\
ising\_n34        &  34 &   3148 &   8410 & 95.6 & 17.8 &     2.8 &  $-$0.2 \\
ising\_n42        &  42 &   4004 &  10623 & 96.3 & 17.0 &     0.3 &     0.0 \\
ising\_n66        &  66 &   6822 &  18120 & 97.8 & 16.5 &     0.2 &     0.0 \\
ising\_n98        &  98 &  10860 &  28796 & 98.5 & 17.0 &     0.2 &     0.0 \\
knn\_n129         & 129 &   4758 &  13083 & 99.0 &  2.6 &     2.5 &  $-$0.3 \\
knn\_n31          &  31 &    909 &   2571 & 96.1 &  3.3 &     2.8 &     0.0 \\
knn\_n341         & 341 &  14022 &  38198 & 99.6 &  2.2 &     2.0 &     0.0 \\
knn\_n41          &  41 &   1242 &   3472 & 96.8 &  3.2 &     2.6 &     0.0 \\
knn\_n67          &  67 &   2199 &   6106 & 98.2 &  2.9 &     2.6 &  $-$0.6 \\
multiplier\_n45   &  45 &   2124 &   4796 &  3.8 & 28.0 &    10.0 &  $-$1.0 \\
multiplier\_n75   &  75 &   6060 &  13619 &  2.8 & 28.5 &     7.4 &  $-$0.6 \\
qft\_n29          &  29 &  36426 &  93851 & 85.8 &  4.7 &  $-$0.9 &     0.0 \\
qugan\_n111       & 111 &  17297 &  48404 & 62.1 & 30.9 &     1.1 &     0.0 \\
qugan\_n39        &  39 &   5085 &  14435 & 62.0 & 32.1 &     1.1 &     0.0 \\
qugan\_n71        &  71 &  10347 &  29108 & 62.4 & 30.5 &     1.1 &     0.0 \\
swap\_test\_n115  & 115 &   4119 &  11604 & 98.9 &  2.7 &     2.5 &  $-$0.4 \\
swap\_test\_n361  & 361 &  14812 &  41093 & 99.7 &  2.3 &     2.2 &  $-$0.1 \\
swap\_test\_n41   &  41 &   1240 &   3558 & 96.8 &  3.3 &     3.0 &     0.0 \\
swap\_test\_n83   &  83 &   2843 &   8055 & 98.5 &  2.9 &     2.7 &  $-$0.7 \\
wstate\_n118      & 118 &   8370 &  23037 & 49.7 & 27.5 &     0.4 &     0.0 \\
wstate\_n36       &  36 &   2034 &   5686 & 48.2 & 25.5 &     2.3 &     0.0 \\
wstate\_n76       &  76 &   5082 &  14026 & 49.3 & 26.7 &     1.1 &     0.0 \\
\addlinespace
\multicolumn{8}{l}{\textbf{FTCircuitBench} (\texttt{hamiltonians\_5trotter})} \\
fermi\_hubbard\_1d\_18q    &  18 &  16540 &  44907 & 56.2 & 16.0 &     1.2 &     0.0 \\
fermi\_hubbard\_2d\_18q    &  18 &  28080 &  78767 & 54.0 & 15.5 &     1.5 &     0.0 \\
heisenberg\_1d\_9q         &   9 &  16486 &  43985 & 72.4 & 24.0 &    13.3 &  $-$0.3 \\
heisenberg\_2d\_9q         &   9 &  40930 & 107022 & 59.7 & 28.0 &    13.9 &     0.0 \\
ising\_1d\_9q              &   9 &   2880 &   7605 & 41.8 & 31.1 &    13.7 &     0.0 \\
ising\_1d\_36q             &  36 &  14040 &  37620 & 49.9 & 15.8 &     3.1 &     0.0 \\
ising\_1d\_64q             &  64 &  24960 &  66880 & 50.5 & 10.0 &     1.8 &     0.0 \\
ising\_2d\_9q              &   9 &   4770 &  12465 & 61.1 & 28.1 &    18.7 &     0.0 \\
ising\_2d\_36q             &  36 &  20880 &  56160 & 81.9 &  3.8 &  $-$0.4 &     0.0 \\
ising\_2d\_triangular\_9q  &   9 &   6390 &  16740 & 57.4 & 32.2 &    22.4 &     0.0 \\
ising\_2d\_triangular\_36q &  36 &  28800 &  76860 & 76.1 & 32.0 &    18.1 &     0.2 \\
\end{longtable}
\endgroup

\clearpage
\twocolumngrid

\bibliography{refs}

\end{document}